\documentclass[journal]{IEEEtran}
\usepackage{amsmath,amsfonts}
\usepackage{algorithmic}
\usepackage{algorithm}
\usepackage{array}
\usepackage[caption=false,font=normalsize,labelfont=sf,textfont=sf]{subfig}
\usepackage{textcomp}
\usepackage{stfloats}
\usepackage{url}
\usepackage{verbatim}
\usepackage{graphicx}
\usepackage{cite}

\usepackage{color}
\usepackage{setspace}
\usepackage{amssymb}
\usepackage{mathrsfs}
\usepackage{bm}
\usepackage{cases}
\usepackage{braket}

\usepackage{booktabs}

\usepackage{hyperref}
\hypersetup{
    colorlinks=true,
    linkcolor=black,
    citecolor=black,
    urlcolor=black,
    pdfborder={0 0 0},
}

\newtheorem{thm}{\bf Theorem}
\newtheorem{rmk}{Remark}
\newtheorem{crl}{\bf Corollary}

\newcommand{\diag}[1]{\mathrm{diag}\!\left(#1\right)}
\newcommand{\vect}[1]{\mathrm{vec}\!\left(#1\right)}

\newcommand{\real}[1]{\mathrm{Re}\!\left(#1\right)}
\newcommand{\imag}[1]{\mathrm{Im}\!\left(#1\right)}
\newcommand{\trace}[1]{\mathrm{Tr}\!\left(#1\right)}

\renewcommand{\IEEEQED}{\IEEEQEDopen}

\begin{document}

\title{LIFT-RAR: A Wideband Transmission Architecture by Leveraging Integrated Field Tuning \\ in Rydberg Atomic Receivers}

\author{Jindiao Huang, Haifan Yin, ~\IEEEmembership{Senior Member,~IEEE}, and Liangcheng Han
        
\thanks{This work was supported in part by the Mobile Information Network-National Science and Technology Major Project under Grant 2026ZD1306400, in part by the Major Program (JD) of Hubei Province under Grant 2025BEA001, and in part by the Fundamental Research Funds for the Central Universities. \textit{(Corresponding author: Haifan Yin.)}

The authors are with the School of Electronic Information and Communications, Huazhong University of Science and Technology, Wuhan 430074, China (e-mail: jindiaohuang@hust.edu.cn; yin@hust.edu.cn; hanlc@hust.edu.cn).
}
}

% \markboth{Journal of \LaTeX\ Class Files,~Vol.~14, No.~8, August~2021}


\maketitle
\begin{abstract}
The vision of future communications demands an integrated space-air-ground network with stringent requirements on receiver sensitivity and power consumption. Rydberg atomic receivers (RARs) have emerged as a promising enabler due to their thermal-noise immunity and ultrahigh sensitivity. However, their practical communication potential is fundamentally constrained by limited instantaneous bandwidth. 
This paper proposes a wideband transmission architecture that exploits spatial advantages to compensate for the limited bandwidth by leveraging integrated field tuning in RAR (LIFT-RAR). 
With magnetic bias applied to the atomic array and a spatial gradient magnetic field configured, the atomic antennas are constructed as space-frequency processors via the Zeeman effect, thereby enabling orthogonal frequency division multiplexing (OFDM).
We further develop a signal transmission model incorporating fluorescence detection under multiple magnetic biases, which establishes an analytical mapping from the incident wideband signal to the fluorescence response of each vapor cell. In addition, a precoding scheme tailored to the space-frequency characteristics of the LIFT-RAR is designed to support OFDM transmission. 
We theoretically derived the fitting accuracy of the proposed model, identified the threshold signal-to-noise ratio (SNR) conditions and the optimal number of frequency bands for achieving rate improvement under the LIFT-RAR architecture, and characterized the spectral efficiency loss induced by imperfect channel estimation.
The proposed architecture and methods significantly enhance the applicability of RARs in practical scenarios.
\end{abstract}


\section{Introduction}
\IEEEPARstart{A}{s} wireless communications evolve toward ubiquitous intelligence and full-domain coverage, future communication is envisioned not merely as an incremental extension of terrestrial cellular networks, but as a space-air-ground integrated information infrastructure that converges communication, sensing, computing, and intelligence \cite{Yu:26MCOM,Xiao:24JSAC,Gao:26MIOT}. 
This paradigm shift expands the performance dimensions of wireless systems. In addition to classical communication metrics, receiver sensitivity, front-end form factor, and power consumption have become critical constraints on ubiquitous coverage, cross-domain collaboration, and endpoint deployment \cite{Chen:25MCOM}.
Conventional radio frequency (RF) receivers are fundamentally limited by thermal noise and microwave circuit structures, making it difficult to satisfy these stringent requirements simultaneously \cite{Jaber:20MMM}. 
In recent years, quantum computation \cite{Nielsen:10CUP}, quantum sensing \cite{Degen:17RMP}, and quantum-enhanced detection \cite{Pezze:18RMP} have been extensively investigated, yielding systematic advances in theoretical modeling and experimental validation \cite{Pirandola:18NP}, thereby establishing a solid foundation for quantum-enabled communications. 
Against this background, Rydberg atomic receivers (RARs) have emerged as a promising quantum communication technology, exploiting the coupling between Rydberg atoms and microwave fields to read out field strength via electromagnetically induced transparency (EIT), Autler-Townes splitting, and atomic heterodyning \cite{Cui:25JSAC,Chen:26TWC,Gong:26TCOM}.
Endowed with ultrahigh sensitivity, wideband tunability, and miniaturization potential, they are regarded as one of the key enabling technologies for space-air-ground integrated networks, able to break the bottlenecks of classical RF reception.

\subsection{Literature Review}
Research on RARs has progressed from basic signal modeling to system-level designs. Early studies focused on translating atomic-physics responses into communication-theoretic models. The authors of \cite{Chen:26TWC} developed wireless channel models compatible with the classical RF framework for RARs, and reported signal-to-noise ratio (SNR) gains of roughly 40-50 dB under the standard quantum limit. To overcome the steady-state limitation of static models, the work of \cite{Zhu:26TWC} applied small-signal perturbation to the master equation and derived closed-form transfer functions for dynamic reception.

Beyond single-antenna reception, RARs have also been extended to multi-antenna and multi-user systems. The work of \cite{Cui:25JSAC} showed that atomic multiple-input-multiple-output (MIMO) detection is fundamentally a nonlinear biased phase-retrieval problem and proposed an EM-GS algorithm for signal recovery. The authors of \cite{Peng:26JSAC} combined RARs with simultaneous wireless information and power transfer (SWIPT) and proposed a self-sustained MIMO network architecture, examining its feasibility for battery-free internet of things.

A key practical limitation of conventional RARs is their limited instantaneous bandwidth, typically only a few hundred kHz, which restricts compatibility with wideband transmission. A five-level multi-carrier RAR proposed in \cite{Wang:26JSAC} raises the bandwidth to 14.7 MHz, and improves channel capacity by roughly 110 times relative to classical RF receivers. Using six-wave mixing, the work in \cite{Chen:26JSAC} achieved a 3-dB bandwidth of about 10 MHz while preserving sensitivity and linearity.

\subsection{Motivation and Contribution}
RARs are widely recognized for their immunity to thermal noise, an advantage that has been extensively validated for enhancing sensing sensitivity. However, their communication potential is fundamentally constrained by their limited instantaneous bandwidth. To address this issue, existing studies have explored two main directions: improving the instantaneous bandwidth of a single atomic antenna and enabling multi-band transmission. 
Although both approaches bring notable improvements, a fundamental solution has yet to be achieved for two reasons.
To begin with, current schemes deliver substantial gains in instantaneous bandwidth over conventional atomic antennas, yet they remain far behind RF receivers, limiting the ability of existing RARs to support wideband transmission.
In addition, multi-band transmission remains highly dependent on the atomic physical structure and lacks flexibility in multi-carrier modes, placing it outside the scope of classical wideband transmission.

Given the difficulty of substantially increasing the instantaneous bandwidth of RARs, we investigate whether wideband transmission can be achieved using multiple narrowband receivers.
Guided by this design principle, we propose a wideband transmission architecture for RARs that trades spatial resources for spectral resources.
Specifically, an external bias magnetic field induces Zeeman splitting of the energy levels of Rydberg atoms, causing the RAR resonance frequency to vary linearly with the magnetic field strength \cite{Yao:26CP,Noah:24PRA,Qimeng:25SJ,Shi:23OE}. This dependence allows us to configure an atomic antenna array comprising multiple vapor cells, with each cell subjected to a different bias magnetic field strength to enable operation in a separate frequency band. The resulting array expands the aggregate reception bandwidth, enabling wideband transmission despite the limited instantaneous bandwidth of individual RARs. 
We refer to this architecture as Leveraging Integrated Field Tuning in Rydberg Atomic Receiver (LIFT-RAR) to reflect its reliance on the coordinated control of optical, magnetic, and electric fields.

This scheme transforms the narrowband disadvantage of RARs into a distinctive space-frequency transmission characteristic and offers two advantages in transmission flexibility. First, the resonant-frequency tuning range based on the Zeeman effect can reach 40 GHz \cite{Yao:26CP}, which makes the flexibility of this scheme in wideband transmission modes far exceed that of multi-band transmission schemes. Second, the magnetic field distribution provides degrees of freedom (DoF) in both time and space. It indicates that by designing the magnetic field tuning scheme, RARs are expected to support multiple wideband transmission schemes such as OFDM and affine frequency division multiplexing (AFDM). This is of great significance for enhancing the application potential of RARs in practical communication scenarios.
The main contributions of our paper are summarized as follows:
\begin{itemize}
    \item{\textbf{Wideband Transmission Architecture via Resource Balance:} Inspired by OFDM space-frequency resource aggregation, we configure atomic antennas as space-frequency processors for parallel wideband reception. Using an atomic antenna array with distinct bias magnetic fields, the resonant frequencies shift linearly via the Zeeman effect, enabling operation at different bands. This scheme balances the spatial and spectral resources of RARs, converting the narrowband limitation into a distinctive space-frequency characteristic with greater flexibility than conventional multi-band schemes.}

    \item{\textbf{Signal Transmission Model with Fluorescence Detection under Multi Magnetic Biases:} We develop a signal transmission model for RARs under multiple magnetic biases with fluorescence detection. By analyzing energy level splitting and resonant frequency shifts under spatially varying magnetic fields, we establish an analytical mapping from the incident wideband signal to the fluorescence response of each vapor cell, capturing amplitude and phase information for accurate detection. This model bridges atomic-level physics and system-level communication performance, providing a theoretical foundation for array-based wideband RAR design.}
    
    \item{\textbf{Precoding Design for OFDM Transmission in RAR:} To enable practical OFDM transmission over the proposed LIFT-RAR architecture, we construct a precoding scheme tailored to the space-frequency characteristics of the multi-cell array. The precoder allocates subcarriers to different vapor cells according to their resonant frequencies and magnetic bias settings. By exploiting temporal and spatial DoF in the magnetic field distribution, the proposed design allows RARs to support OFDM waveforms and enhances their practical applicability.}

    \item{\textbf{Theoretical Performance Analysis for LIFT-RAR:} We theoretically derive the fitting accuracy of the proposed linear model. Under the LIFT-RAR architecture, we identify the threshold SNR condition for achievable rate improvement, together with the optimal number of transmission carriers. We further characterize the spectral efficiency loss caused by imperfect channel estimation. These results provide a theoretical basis for evaluating the practical applicability of the proposed LIFT-RAR.}
\end{itemize}

\subsection{Organization and Notation}
\textit{Organization:} The remainder of this paper is organized as follows. The quantum mechanism of the RAR under magnetic biasing is discussed first in Sec. \ref{secMec}, followed by the wideband transmission model in Sec. \ref{secMdl}. In Sec. \ref{secPcd}, we formulate the precoding and optimization problem. Simulation results are presented in Sec. \ref{secNumRes}, and conclusions are drawn in Sec. \ref{secConcl}.

\textit{Notation:} Matrices and vectors are denoted by boldface letters. $\mathbf{X}^{-1}$, $\mathbf{X}^{*}$, $\mathbf{X}^{T}$, and $\mathbf{X}^{H}$ denote the inverse, conjugate, transpose, and conjugate transpose, respectively.
For matrices $\mathbf{X}$ and $\mathbf{Y}$, the Hadamard product and division are denoted by $\mathbf{X}\circ\mathbf{Y}$ and $\mathbf{X}\oslash\mathbf{Y}$, respectively.
$\mathrm{diag}(\mathbf{x})$ denotes a diagonal matrix whose diagonal entries are given by the vector $\mathbf{x}$. $\mathcal{CN}(0,\sigma^2)$ denotes the circularly symmetric complex Gaussian distribution with zero mean and variance $\sigma^2$. $\mathrm{Re}(\cdot)$, $\mathrm{Im}(\cdot)$, $\mathrm{Tr}(\cdot)$, $\mathrm{det}(\cdot)$, and $\mathbb{E}[\cdot]$ denote the real part, imaginary part, trace, determinant, and expectation, respectively. $[X, Y]$ denotes the commutator $XY - YX$, and $\{X, Y\}$ denotes the anti-commutator $XY + YX$.

\section{Machanism of Radberg Atoms} \label{secMec}
In this section, we first present the basic RAR model under conventional conditions. We then analyze the Zeeman effect of RAR under a bias magnetic field, and discuss in detail the transition path selection, energy level shifts, and resonance frequency tuning. These results provide the physical foundation for LIFT-RAR.

\subsection{Fundamental Physics} \label{secMecFund}
Consider a superheterodyne Rydberg atomic receiver based on a standard four-level scheme. The system first employs a probe laser $E_{\mathrm{P}}(t)$ to excite the atoms in the vapor cell from the ground state $\ket{1}$ to a low-lying excited state $\ket{2}$, followed by a coupling laser $E_{\mathrm{C}}(t)$ that drives the transition from $\ket{2}$ to the highly excited Rydberg state $\ket{3}$. Finally, the local oscillator signal $E_{\mathrm{LO}}(t)$ and the information-carrying RF signal $E_{\mathrm{sig}}(t)$ jointly act on the Rydberg state $\ket{3}$, driving the atomic transition to an adjacent Rydberg state $\ket{4}$. For field $\mathrm{X} \in \{\mathrm{P}, \mathrm{C}, \mathrm{RF}\}$, denote $\Delta_{\mathrm{X}}$ as the frequency detuning from resonance, and define the Rabi frequency as
\begin{align}
    \Omega_{\mathrm{X}}
        = \frac{\mu_{\mathrm{X}}}{\hbar}|E_{\mathrm{X}}(t)|, \label{eqRabi}
\end{align}
where $\hbar$ is the reduced Planck constant and $\mu_{\mathrm{X}}$ represents the dipole moment associated with the level transition driven by $E_{\mathrm{X}}(t)$. Thus, the quantum system described above can be characterized by the following $\hbar$-normalized Hamiltonian:
\begin{align}
    \mathbf{H}
        = \frac{1}{2}
        \begin{bmatrix}
            0               & \Omega_{\mathrm{P}}   & 0                   & 0 \\
            \Omega_{\mathrm{P}} & -2\Delta_2        & \Omega_{\mathrm{C}}     & 0 \\
            0               & \Omega_{\mathrm{C}}   & -2\Delta_3          & \Omega_{\mathrm{RF}} \\
            0               & 0                 & \Omega_{\mathrm{RF}}    & -2\Delta_4 
        \end{bmatrix},
\end{align}
where the detunings associated with each state are defined as $\Delta_2 = \Delta_{\mathrm{P}}$, $\Delta_3 = \Delta_{\mathrm{P}} + \Delta_{\mathrm{C}}$, and $\Delta_4 = \Delta_{\mathrm{P}} + \Delta_{\mathrm{C}} + \Delta_{\mathrm{RF}}$.

The effect of external electromagnetic field variations on the RAR state is directly reflected in the population distribution of atoms among different energy levels. The time evolution of the density matrix $\bm{\rho}$ for this four-level system is governed by the master equation as \cite{Chen:26TWC}
\begin{align}
    \frac{\partial \bm{\rho}}{\partial t}
        = -\jmath [\mathbf{H}, \bm{\rho}] -\frac{1}{2}\{\bm{\Gamma}, \bm{\rho}\} + \bm{\Lambda}, \label{eqMaster}
\end{align}
in which the relaxation matrix $\bm{\Gamma}$ and decay matrix $\bm{\Lambda}$ are given by
\begin{align}
    \bm{\Gamma} 
        &= \diag{[0, \gamma_2, \gamma_3, \gamma_4]}, \\
    \bm{\Lambda}
        &= \diag{[\gamma_2 \rho_{22}, \gamma_3 \rho_{33}, \gamma_4 \rho_{44}, 0]},
\end{align}
where $\gamma_i$ denotes the spontaneous decay rate of state $\ket{i}$ and $\rho_{ij}$ represents the $(i,j)$-th entry of $\bm{\rho}$. As discussed in \cite{Chen:26TWC}, although Eq. (\ref{eqMaster}) is intractable, it admits a closed-form solution at steady-state $\partial \bm{\rho}/\partial t = 0$, which is given by
\begin{align}
    \rho_{21}
        = \frac{-\jmath\Omega_{\mathrm{P}}}{2\gamma_{21} - \jmath2\Delta_2 + \frac{\Omega_{\mathrm{C}}^2}{2\gamma_{31} - \jmath2\Delta_3 + \frac{\Omega_{\mathrm{RF}}^2}{2\gamma_{41} - \jmath2\Delta_4}} },
\end{align}
where $\gamma_{ij} = (\gamma_i + \gamma_j)/2$. Under the common experimental conditions of a probe laser operated at resonance ($\Delta_{\mathrm{P}} = 0$), and negligible decay from the Rydberg states ($\gamma_{41}, \gamma_{31} \ll \gamma_{21}$), the steady-state solution of $\rho_{21}$ is further simplified to
\begin{align}
    \rho_{21}
        = \frac{-\jmath\Omega_{\mathrm{P}}}{2\gamma_{21} + \frac{\Omega_{\mathrm{C}}^2}{- \jmath2\Delta_3 + \frac{\Omega_{\mathrm{RF}}^2}{- \jmath2\Delta_4}} } 
        = \frac{\Omega_{\mathrm{P}}}{2} \cdot \frac{\mathcal{A}(\Omega_{\mathrm{RF}}) - \jmath \gamma_{21}}{\gamma_{21}^2 + \mathcal{A}^2(\Omega_{\mathrm{RF}})}, \label{eqRho21}
\end{align}
with
\begin{align}
    \mathcal{A}(\Omega_{\mathrm{RF}})   
        = \frac{\Delta_{4} \Omega_{\mathrm{C}}^2}{4\Delta_{3} \Delta_{4} - \Omega_{\mathrm{RF}}^2}.
\end{align}

\begin{figure*}[!t]
    \centering
    \includegraphics[width=.95\textwidth]{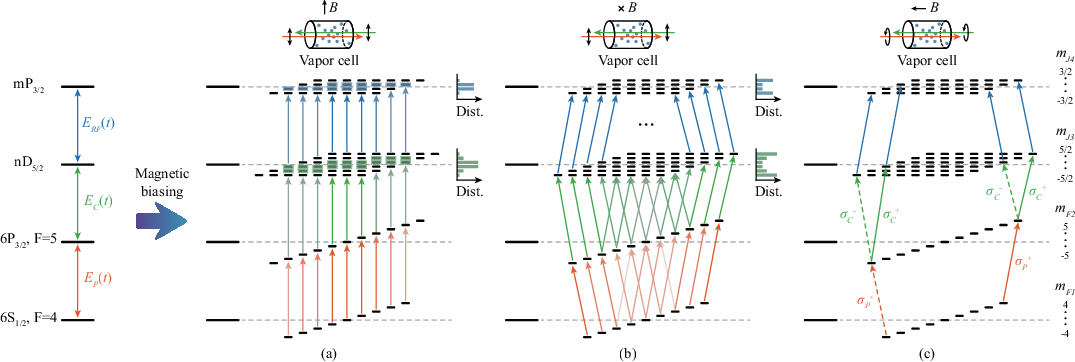}
    \caption{Zeeman splitting of the Rydberg atomic energy levels and the corresponding transition paths under different polarization configurations. (a) Sublevel structure of the involved states. (b) Allowed transitions for different polarization combinations. (c) Highest-lying and lowest-lying transition paths selected by specific circular polarizations.}
    \label{figPolPat}
\end{figure*}

In this paper, we still adopt the approach of sensing the RF signal by measuring the probe laser intensity with a photodetector. Following the micro-element method established in \cite{Guo:25TCOM}, the total power transmission ratio through a vapor cell of length L is characterized as
\begin{align}
    \frac{P_{\mathrm{out}}}{P_{\mathrm{in}}}
        =& \exp\left( \int_{0}^{L} \frac{2 k_{\mathrm{P}} N_0 \mu_{\mathrm{P}}^2}{\epsilon_0 \hbar \Omega_{\mathrm{P}}} \cdot \imag{\rho_{21}} dx \right), \label{eqPTR}
\end{align}
where $k_{\mathrm{P}}$ is the wavenumber of the probe laser, $N_0$ is the atomic density inside the vapor cell, and $\epsilon_0$ is the vacuum permittivity.

\subsection{Zeeman-tuned Electrometry} \label{secMecTune}
The response of RAR to external EM fields is strictly constrained by its intrinsic energy level structure, which limits the receiver to effective operation only within an extremely narrow bandwidth around a specified frequency. This lack of tunability severely restricts the application potential of RAR in practical scenarios. It has been demonstrated that inducing controllable modifications of the atomic energy levels via external bias electric or magnetic fields enables resonance at arbitrary frequencies over an ultra-wide spectrum, providing a viable solution to this limitation \cite{Yao:26CP}. In the following, we will describe how to achieve effective tuning of the RAR resonant frequency via magnetic field biasing.

Under a strong magnetic field, each energy level of the quantum system splits into a number of sublevels, with the specific splitting pattern determined by the angular momentum. Let $m_{Ji}$ and $m_{Fj}$ represent the quantum numbers of the Rydberg state $\ket{i}$ and low-lying state $\ket{j}$, respectively. The permissible values after the splitting are then given by
\begin{align}
    m_{Ji}
        \in& \{-J_i, -J_i+1, \cdots, J_i \}, \\ 
    m_{Fj}
        \in& \{-F_j, -F_j+1, \cdots, F_j\},
\end{align}
where $J_i$ and $F_j$ denote the total electronic angular momentum of state $\ket{i}$ and the total atomic angular momentum of state $\ket{j}$, respectively. For the atomic species and original energy level employed in this work, the resulting sublevel structure is shown in Fig. \ref{figPolPat}. 

% \begin{figure}[!t]
%     \centering
%     \includegraphics[width=\columnwidth]{figures/figEngLvl.eps}
%     \caption{The channel prediction error of the QUEST-OMP method across differnet UE speeds.}
%     \label{figEngLvl}
% \end{figure}

It should be noted that, under these conditions, multiple transition paths exist for the atomic energy levels, and which path is actually taken is determined jointly by the polarization type and direction of lasers \cite{Noah:24PRA}. Fig. \ref{figPolPat} illustrates the specific transition paths generated by various combinations of polarization type and direction. Crucially, when the magnetic field is oriented along the direction of laser propagation and the laser is circularly polarized, the quantum system possesses only one atomic population distribution. Denote the left-hand and right-hand circular polarizations of field X by $\sigma_{\mathrm{X}}^+$ and $\sigma_{\mathrm{X}}^-$, respectively. As shown in Fig. \ref{figPolPat}(c), the polarization combinations $\sigma_{\mathrm{P}}^+ \sigma_{\mathrm{C}}^+$ and $\sigma_{\mathrm{P}}^- \sigma_{\mathrm{C}}^-$ lead to the highest-lying and lowest-lying transition paths, respectively.

This alteration of the level structure necessarily results in a shift of the transition energy and a change in the transition dipole. The energy shift in state $\ket{i}$ is given by
\begin{align}
    f_{\ket{i}} 
        &= \frac{\mu_B B}{2\pi\hbar} \times \left\{
        \begin{aligned}
            &g_{Ji}m_{Ji},\text{ Rydberg state}\\
            &g_{Fi}m_{Fi},\text{ low-lying state}
        \end{aligned} \right.,
\end{align}
where $\mu_B$ is the Bohr magneton and $B$ is the magnetic field intensity. Lan\'{d}e g factors of state $\ket{i}$ are described as \cite{Foot:04OUP}
\begin{subequations}
    \begin{align}
        g_{Ji}
            &\approx \frac{3}{2} + \frac{S_i(S_i+1) - L_i(L_i+1)}{2J_i(J_i+1)}, \\
        g_{Fi}
            &\approx g_{Ji}\left[ \frac{1}{2} + \frac{J_i(J_i+1) - I_i(I_i+1)}{2F_i(F_i+1)} \right],
    \end{align}
\end{subequations}
with orbital angular momentum $L_i$, nuclear spin angular momentum $I_i$, and spin angular momentum $S_i = J_i - L_i$. In summary, the Hamiltonian under magnetic biasing can be expressed as
\begin{align}
    \tilde{\mathbf{H}}
        = \frac{1}{2}
        \begin{bmatrix}
            0                        & \tilde{\Omega}_{\mathrm{P}}   & 0                           & 0 \\
            \tilde{\Omega}_{\mathrm{P}}  & -2\tilde{\Delta}_2        & \tilde{\Omega}_{\mathrm{C}}     & 0 \\
            0                        & \tilde{\Omega}_{\mathrm{C}}   & -2\tilde{\Delta}_3          & \tilde{\Omega}_{\mathrm{RF}} \\
            0                        & 0                         & \tilde{\Omega}_{\mathrm{RF}}    & -2\tilde{\Delta}_4 
        \end{bmatrix},
\end{align}
where $\tilde{\Delta}_i = \Delta_i + 2\pi(f_{\ket{i}} - f_{\ket{1}})$ and $\tilde{\Omega}_{\mathrm{X}} = \Omega_{\mathrm{X}} \cdot \tilde{\mu}_{\mathrm{X}}/\mu_{\mathrm{X}}$. Therefore, re-solving the master equation yields the density matrix components under magnetic biasing as
\begin{align}
    \tilde{\rho}_{21}
        &= \frac{\tilde{\Omega}_{\mathrm{P}}}{2} \cdot \frac{\tilde{\mathcal{A}}(\tilde{\Omega}_{\mathrm{RF}}) - \jmath \gamma_{21}}{\gamma_{21}^2 + \tilde{\mathcal{A}}^2(\tilde{\Omega}_{\mathrm{RF}})}, \\
    \tilde{\mathcal{A}}(\tilde{\Omega}_{\mathrm{RF}})   
        &= \frac{\tilde{\Delta}_{4} \tilde{\Omega}_{\mathrm{C}}^2}{4\tilde{\Delta}_{3} \tilde{\Delta}_{4} - \tilde{\Omega}_{\mathrm{RF}}^2}.
\end{align}

The preceding discussion highlights the need for coordinated optical and magnetic control in the presence of an external magnetic field. Laser polarization governs the accessible atomic transition pathways and consequently influences the coupling terms in the RAR response model. Meanwhile, Zeeman shifts of the relevant atomic energy levels can alter both optical and RF transition frequencies. The laser frequencies may therefore need to be adjusted as the magnetic field varies to preserve the desired optical detunings and maintain high RAR sensitivity.

\section{Wideband Transmission Model} \label{secMdl}
In this section, we develop the LIFT-RAR wideband transmission model. We first present the space-frequency resource trading principle, where a gradient magnetic field assigns different subcarriers to multiple vapor cells. We then derive the fluorescence detection quantum response under multiple magnetic biases and establish an analytical mapping from the incident wideband signal to the fluorescence response of each vapor cell. Finally, we formulate the uplink wideband MIMO channel and received signal models under space division multiple access (SDMA).

\subsection{Basic Concept} \label{secMdlCpt}
Insufficient instantaneous bandwidth and the lack of tunability are important factors that limit the practical application potential of conventional RAR in data transmission. The lack of these two capabilities prevents the RAR from performing wideband transmission over arbitrarily selectable frequency bands, and limits it to multi-band transmission only at specific frequency points. Adjusting the level structure to enhance the instantaneous bandwidth is a viable approach to relieve the shortage of wideband transmission \cite{Borowka:24NP}. However, the bandwidth gain remains insufficient to meet the wideband criteria commonly adopted in traditional communication contexts. In the following, we construct a wideband transmission architecture for the RAR based on Zeeman-tuned electrometry as discussed in Sec. \ref{secMecTune}.

\begin{figure}[!t]
    \centering
    \includegraphics[width=.9\columnwidth]{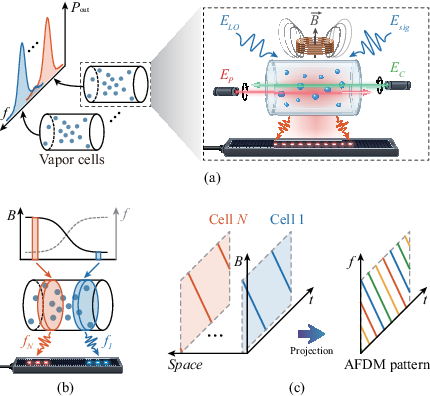}
    \caption{Schematic of the proposed LIFT-RAR wideband transmission architecture. (a) Space-frequency processing with multiple vapor cells under distinct bias magnetic fields. (b) Spatially resolved frequency response induced by a gradient magnetic field and fluorescence detection. (c) Extension to the time-frequency domain for supporting AFDM and other multicarrier waveforms.}
    \label{figSysStr}
\end{figure}

The core idea of our design is to sacrifice spatial resources in exchange for frequency-domain resources. In the spatial-frequency domain, a single Rydberg-atom antenna can be regarded as a narrowband filter, which motivates the use of multiple antennas to achieve wideband operation through spatial multiplexing. Specifically, a gradient magnetic field is applied to the system, such that each atomic antenna exhibits a distinct resonant frequency. In this configuration, each antenna at a different spatial location corresponds to a specific frequency-domain subcarrier, thus achieving spatial parallel decomposition of the wideband signal. At the same time, fluorescence detection is adopted to monitor the spatial variation of the probe laser, thereby compensating for the loss in spatial DoF. A schematic diagram of this wideband communication architecture is shown in Fig. \ref{figSysStr}(a).

\begin{rmk}
    The bias magnetic field introduces additional DoF to the system, endowing it with great potential for expansion in both the spatial and temporal domains as illustrated in Fig. \ref{figSysStr}(b)-(c). This magnetic DoF is manifested as
    \begin{itemize}
        \item \textbf{Space-frequency domain expansion:} The present discussion is limited to a uniform magnetic field within the vapor cell. Under a spatially inhomogeneous magnetic field, the frequency response becomes spatially resolved. This spatial dependence suggests that a single atomic antenna could support flexible multicarrier reception.
        \item \textbf{Time-frequency domain expansion:} Temporal modulation of the magnetic field induces corresponding shifts in the frequency response of the LIFT-RAR. This modulation could enable the system to support transmission schemes such as orthogonal time frequency space (OTFS) modulation and affine frequency division multiplexing (AFDM).
    \end{itemize}
\end{rmk}

The magnetic DoF described above enable diverse vapor cell configurations and flexible tradeoffs between reception bandwidth and spatial combining gain. For example, allocating additional vapor cells to frequency bands with favorable channel conditions could increase the achievable transmission rate through joint reception. By enabling OFDM reception within a single vapor cell through the configuration shown in Fig. \ref{figSysStr}(b), LIFT-RAR also has the potential to support integrated sensing and communications (ISAC) in distributed MIMO architectures.

\subsection{Quantum Response} \label{secMdlQnt}
The instantaneous bandwidth of a classical four-level RAR is typically within 1 MHz. Although the energy level structure and optical path can be adjusted, the resulting bandwidth remains limited to the order of 10 MHz \cite{Wang:26JSAC,Chen:26TWC}. Therefore, for wideband communication scenarios with a subcarrier spacing of about 10 MHz, the RAR considered in this work can be modeled as a space-frequency narrowband filter, which responds effectively only to signals within its resonant band. This assumption has also been verified by numerical simulations, with the results presented in Sec. \ref{secNumRes}. In the following, we will derive and analyze the system based on this narrowband response assumption.

For the superheterodyne Rydberg atomic receiver, denote the LO signal of the $k$-th atomic vapor cell as $E_{\mathrm{LO}, k}(t) = A_{\mathrm{LO},k} e^{\jmath(\omega_{\mathrm{LO},k}t + \phi_{\mathrm{LO},k})}$. Assume $P$ propagation paths and a transmitted baseband signal $s(t)$ with unit power. The received information-carrying signal at the $k$-th cell is given by
\begin{align}
    E_{\mathrm{sig}, k}(x,t)
        =& \sum_{p=1}^P \underbrace{\beta_p e^{\jmath \omega_k \tau_p} e^{\jmath \nu_0 (\varphi_p x + \vartheta_p y_k )} e^{\jmath \omega_n t} s(t)}_{E_{\mathrm{sig}, k}^{(p)}(x,t)}, \label{eqEsign}
\end{align}
where $\nu_0$ is the wavenumber of the central frequency. The complex amplitude and delay of the $p$-th path are denoted by $\beta_p$ and $\tau_p$, respectively. The direction of arrival is described by $\varphi_p$ and $\vartheta_p$, which are defined as $\varphi_p \triangleq \sin\theta_p \sin\phi_p$ and $\vartheta_p \triangleq \cos\theta_p$ with zenith angle $\theta_p$ and azimuth angle $\phi_p$.

Since the general state response of the RAR does not admit a closed-form solution, we consider the LO-dominated linear operating region of the RAR to facilitate a quantitative performance analysis. Under the condition that the LO field is much stronger than information field, i.e., $|E_{\mathrm{LO}, k}| \gg |E_{\mathrm{sig}, k}|$, the function $\varrho(\tilde{\Omega}_{\mathrm{RF}, k}) \triangleq \imag{\tilde{\rho}_{21, k}}$ can be linearly approximated via a first-order Taylor expansion about the operating point $\tilde{\Omega}_{\mathrm{LO}, k}$ as
\begin{align}
    \varrho(x) 
        =& -\frac{\gamma_{21,k} \tilde{\Omega}_{\mathrm{P}, k}}{2} \cdot \frac{1}{\gamma_{21, k}^2 + \tilde{\mathcal{A}}^2(x)}\nonumber \\
        \approx& \varrho(\tilde{\Omega}_{\mathrm{LO}, k}) + \dot{\varrho}(\tilde{\Omega}_{\mathrm{LO}, k}) (x - \tilde{\Omega}_{\mathrm{LO}, k}), \label{eqFApx} \\
    \dot{\varrho}(x)
        =& \frac{2 \gamma_{21,k} \tilde{\Omega}_{\mathrm{P}, k}}{\tilde{\Delta}_{4,k} \tilde{\Omega}_{\mathrm{C}, k}^2} 
           \cdot \frac{x \tilde{\mathcal{A}}^3(x)}{[ \gamma_{21,k}^2 + \tilde{\mathcal{A}}^2(x) ]^2},
\end{align}
where $\tilde{\Omega}_{\mathrm{LO}, k} = \tilde{\mu}_{\mathrm{RF}, k} |E_{\mathrm{LO}, k}|/\hbar$ and $\dot{\varrho}(x)$ is the first-order derivative of $\varrho(x)$. From Eq. (\ref{eqRabi}) and Eq. (\ref{eqEsign}), $\tilde{\Omega}_{\mathrm{RF}, k} - \tilde{\Omega}_{\mathrm{LO}, k}$ is approximated by
\begin{align}
    \tilde{\Omega}_{\mathrm{RF}, k} - \tilde{\Omega}_{\mathrm{LO}, k} 
        &= \frac{\tilde{\mu}_{\mathrm{RF}, k}}{\hbar} (|E_{\mathrm{LO}, k} + E_{\mathrm{sig}, k}| - |E_{\mathrm{LO}, k}|) \nonumber \\
        &\approx \frac{\tilde{\mu}_{\mathrm{RF}, k}}{\hbar} \real{E_{\mathrm{sig}, k} e^{-\jmath\arg(E_{\mathrm{LO}, k})}}, \label{eqLApx}
\end{align}
The validity of this approximation stems from the fact that the RAR is operated in the LO-dominated regime, where the cross-terms and quadratic terms in the original expression become negligible.
Combining Eq. \eqref{eqFApx} and \eqref{eqLApx}, the linear approximation of $\varrho(\tilde{\Omega}_{\mathrm{RF},k})$ is given by
\begin{align}
    \hat{\varrho}(\tilde{\Omega}_{\mathrm{RF},k} \!) \!\!
        = \!\! \varrho(\tilde{\Omega}_{\mathrm{LO}, k} \!) \!
         + \! \frac{\tilde{\mu}_{\mathrm{RF}, k}}{\hbar} \dot{\varrho}(\tilde{\Omega}_{\mathrm{LO}, k} \!) \real{ \!\! E_{\mathrm{sig}, k} e^{-\jmath\arg(E_{\mathrm{LO}, k} \!)}\!}\!\!.
\end{align}
And the boundary of approximation error is presented in the following theorem.

\begin{thm} \label{thmApxErr}
    For the $k$-th vapor cell, the intensity of $E_{\mathrm{sig},k}$ is assumed to attain the following maximum value:
    \begin{equation}
        |E_{\mathrm{sig},k}|
            \le A_{\max,k}
            \triangleq \epsilon_{\mathrm{LO},k}A_{\mathrm{LO},k},
            0<\epsilon_{\mathrm{LO},k}<1. \label{eq:t4en-peak}
    \end{equation}
    Assume that $\varrho(x)$ is twice continuously differentiable on
    \begin{equation}
        \mathcal{X}_k
            \triangleq \left\{x \in \mathbb R:
                |x - \tilde{\Omega}_{\mathrm{LO},k}| \le \frac{\tilde{\mu}_{\mathrm{RF},k}}{\hbar} A_{\max,k} \right\}. \label{eq:t4en-interval}
    \end{equation}
    Denote $\| \ddot{\varrho} \|_{\infty} \triangleq \sup_{x \in \mathcal{X}_k}|\ddot{\varrho}(x)|$ as the supremum of the second derivative of $\varrho(x)$. Then, the approximation error is bounded by
    \begin{align}
        |e_{\varrho,k}|
            =& |\varrho(\tilde{\Omega}_{\mathrm{RF},k}) - \hat{\varrho}(\tilde{\Omega}_{\mathrm{RF},k})| \nonumber \\
            \le& \!\! \left[ \frac{\tilde{\mu}_{\mathrm{RF},k}|\dot{\varrho}(\tilde{\Omega}_{\mathrm{LO},k})|}{2\hbar(A_{\mathrm{LO},k} \!-\! A_{\mathrm{max},k})} \!+\! \frac{\tilde{\mu}_{\mathrm{RF},k}^2\| \ddot{\varrho} \|_{\infty}}{2\hbar^2} \right] \!\! |E_{\mathrm{sig},k}|^2.
    \end{align}
\end{thm}
\begin{IEEEproof}
    The proof can be found in Appendix \ref{apxApxErr}.
\end{IEEEproof}

As analyzed in \cite{Han:26TCOM}, fluorescence detection provides an effective means of extracting spatial variations in the atomic vapor cell. In mathematical terms, the expression for fluorescence detection is equivalent to the windowed integral form of Eq. (\ref{eqPTR}). Assume the vapor cell of length $L$ to be partitioned into $N_r$ regions. By combining Eq. (\ref{eqPTR}) and Eq. (\ref{eqFApx}), the fluorescence image for the $r$-th region is obtained as
\begin{align}
    \ln\left( \frac{P_{k,r}}{P_{\mathrm{in}}} \right) 
        =& \int_{0}^{L} R_r(x) C_k \imag{\tilde{\rho}_{21,k}} dx \nonumber \\
        \approx& \int_{0}^{L} R_r(x) C_k \dot{\varrho}(\tilde{\Omega}_{\mathrm{LO}, k}) (\tilde{\Omega}_{\mathrm{RF}, k} - \tilde{\Omega}_{\mathrm{LO}, k}) dx \nonumber \\
         &+ C_k \varrho(\tilde{\Omega}_{\mathrm{LO}, k}) \int_{0}^{L} R_r(x) dx \nonumber \\
        \approx& \real{\!\! \varsigma_k \int_{0}^{L} \!\!\!\! R_r(x) E_{\mathrm{sig}, k}^{\mathrm{IF}}(x,t) dx \!\!} \!\!+\! \ln(P_{k}), \label{eqPmn}
\end{align}
where $R_r(x)$ denotes the rectangular window function with a width of $\Delta x$, and
\begin{align}
    C_k
        =& \frac{2 k_{\mathrm{P}, k} N_0 \tilde{\mu}_{\mathrm{P},k}^2}{\epsilon_0 \hbar \tilde{\Omega}_{\mathrm{P,k}}}, \\
    \ln(P_k)
        =& C_k \mathcal{R}_r(0) \varrho(\tilde{\Omega}_{\mathrm{LO},k}), \nonumber \\
     \varsigma_k
        =&  C_k \frac{\tilde{\mu}_{\mathrm{RF},k}}{\hbar} \dot{\varrho}(\tilde{\Omega}_{\mathrm{LO}, k}). \label{eqRARGain}
\end{align}
From the definition of the Fourier transform, it follows that $\mathcal{R}_r(\omega) = \int R_r(x) e^{\jmath \omega x} dx$. Consequently, from Eq. (\ref{eqEsign}), the following result is derived:
\begin{align}
    \int_{0}^{L}\!\!\!\!\! R_r(x) E_{\mathrm{sig}, k}(x,t) dx \!
    &= \! \sum_{p=1}^P \int_{0}^{L}\!\!\!\! R_r(x) E_{\mathrm{sig}, k}^{(p)}(x,t) dx \nonumber \\
    &= \! \sum_{p=1}^P \! E_{\mathrm{sig}, k}^{(p)}(0,t) \!\!\! \int_{0}^{L}\!\!\!\! R_r(x) e^{\jmath \nu_0 \varphi_p x} dx \nonumber \\
    &= \! \sum_{p=1}^P \mathcal{R}_r(\nu_0 \varphi_p) E_{\mathrm{sig}, k}^{(p)}(0,t). \label{eqWFT}
\end{align}
Define the reference window function as $R_0(x) = \text{rect}(x/\Delta x)$, such that the window function family obeys $R_r(x) = R_0(x - x_r)$ with $x_r = (r - 0.5)\Delta x$. From the properties of the Fourier transform, it follows that $\mathcal{R}_r(\nu_0 \varphi_p) = \mathcal{R}_0(\nu_0 \varphi_p) e^{\jmath \nu_0 \varphi_p x_r}$. Substituting Eq. (\ref{eqWFT}) into (\ref{eqPmn}) yields the received signal as 
\begin{align}
    \ln \!\! \left(\!\! \frac{P_{k,r}}{P_{\mathrm{in}}} \!\!\right) \!
        \approx& \! \sum_{p=1}^P \real{\! \varsigma_k \mathcal{R}_0(\nu_0 \varphi_p) E_{\mathrm{sig}, k}^{(p)}(x_r,t) \!} \!\!+\! \ln(P_k).
\end{align}

The detected optical power produces a photocurrent given by $I_{k,u}(t) = \frac{q_e \eta}{\hbar \omega_p} P_{k,u}(t)$. A voltage is produced by the photocurrent across a load, which is further amplified by a low noise amplifier (LNA) (gain $G_{\mathrm{LNA}}$). Consequently, the amplified voltage is expressed as $V_{k,u}(t) = \sqrt{G_{\mathrm{LNA}}} I_{k,u}(t)$. After down-converting the voltage signal using signal $e^{\jmath (\omega_s - \omega_{\mathrm{LO},k})t}$ and canceling the DC offset through calibration, the equivalent baseband signal is obtained
\begin{align}
    y_{k,r}(t) \!\!
        = \! \varsigma_k \! \sum_{p=1}^P \mathcal{R}_0(\nu_0 \varphi_p) \beta_p e^{\jmath \omega_k \tau_p} e^{\jmath \nu_0 (\varphi_p x_r + \vartheta_p y_k )} s(t).
\end{align}

\subsection{Uplink Signal Model} \label{secMdlSig}
Consider an uplink multiuser MIMO system with the LIFT-RAR at the base station (BS). The BS serves $N_u$ user equipments (UE) under SDMA, each equipped with $N_t$ transmit antennas. As discussed in Sec.~\ref{secMdlQnt}, the LIFT-RAR operating in the linear regime preserves the multipath structure of the propagation channel while applying a linear gain to each path contribution. Under the 3GPP clustered delay line (CDL) channel model \cite{3GPP:TR38901}, the channel vector from the $n$-th transmit antenna of the $u$-th UE to the BS on the $k$-th subcarrier is given by
\begin{align}
    \bm{\hbar}_{k,u}^{(n)}
        =& \varsigma_k \sum_{p=1}^{P} \varkappa_{k,p}
        e^{\jmath \nu_0 \mathbf{r}_{p}^T \mathbf{d}_{u}^{(n)}}
        \mathbf{a}_{k,p} \in \mathbb{C}^{N_r}, \\
    \varkappa_{k,p}
        =& \mathcal{R}_0(\nu_0 \varphi_p) \beta_p
        e^{\jmath\omega_k\tau_p},
\end{align}
where $\mathbf{r}_{p}$ denotes the unit direction vector associated with the $p$-th path, and $\mathbf{d}_{u}^{(n)}$ denotes the position vector of the $n$-th transmit antenna of the $u$-th UE. The corresponding receive steering vector $\mathbf{a}_{k,p}$ is defined as
\begin{align}
    \mathbf{a}_{k,p}
        &= \begin{bmatrix}
            e^{\jmath \nu_0 (\varphi_p x_1 + \vartheta_p y_k)}
            & \cdots &
            e^{\jmath \nu_0 (\varphi_p x_{N_r} + \vartheta_p y_k)}
        \end{bmatrix}^T.
\end{align}
The uplink channel matrix from UE to the BS on subcarrier $f_k$ can then be expressed as
\begin{align}
    \bm{\mathcal{H}}_{k,u} \!\!
        = \!\! \begin{bmatrix}
            \bm{\hbar}_{k,u}^{(1)} &
            \cdots &
            \bm{\hbar}_{k,u}^{(N_t)}
        \end{bmatrix} \!\!
        = \!\! \varsigma_k \cdot \mathbf{A}_k \bm{\Xi}_k \bm{\Psi}_u
        \in \mathbb{C}^{N_r \times N_t}, \label{eqH}
\end{align}
where $\mathbf{A}_k$ collects the $P$ receive steering vectors
\begin{align}
    \mathbf{A}_k
        = \begin{bmatrix}
            \mathbf{a}_{k,1} & \mathbf{a}_{k,2} & \cdots & \mathbf{a}_{k,P}
        \end{bmatrix}
        \in \mathbb{C}^{N_r \times P},
\end{align}
$\bm{\Xi}_k$ is the diagonal matrix of path coefficients
\begin{align}
    \bm{\Xi}_k
        =& \diag{[\varkappa_{k,1}, \varkappa_{k,2}, \cdots, \varkappa_{k,P}]}
        \in \mathbb{C}^{P \times P},
\end{align}
and $\bm{\Psi}_u$ captures the transmit array response of UE
\begin{align}
    \bm{\Psi}_u \!
        &= \! \begin{bmatrix}
            \bm{\psi}_u^{(1)} & \bm{\psi}_u^{(2)} & \cdots & \bm{\psi}_u^{(N_t)}
        \end{bmatrix}
        \in \mathbb{C}^{P \times N_t}, \\
    \bm{\psi}_u^{(n)} \!
        &= \! \begin{bmatrix}
            e^{\jmath \nu_0 \mathbf{r}_{1}^T \mathbf{d}_{u}^{(n)}}
            & \!\!\!\! \cdots \!\!\!\! &
            e^{\jmath \nu_0 \mathbf{r}_{P}^T \mathbf{d}_{u}^{(n)}}
        \end{bmatrix}^T
        \!\!\!\! \in \mathbb{C}^{P}.
\end{align}

For the $u$-th UE, the precoding matrix $\mathbf{V}_{k,u} \in \mathbb{C}^{N_t \times S}$ satisfies the transmit power constraint $\trace{\mathbf{V}_{k,u}\mathbf{V}_{k,u}^H} \leq \mathcal{P}_{k,u}$. The received signal vector at the BS, $\mathbf{y}_k \in \mathbb{C}^{N_r}$, is given by
\begin{align}
    \mathbf{y}_k
        = \sum_{u=1}^{N_u}
        \bm{\mathcal{H}}_{k,u} \mathbf{V}_{k,u} \mathbf{s}_{k,u}
        + \mathbf{n}_k, \label{eqSigMdl}
\end{align}
where $\mathbf{s}_{k,u} \in \mathbb{C}^{S}$ is the transmitted symbol vector with unit-variance entries.

Let $\mathbf{U}_{k,u} \in \mathbb{C}^{N_r \times S}$ denote the receive combining matrix for the $u$-th UE on subcarrier $f_k$. The estimated symbol vector is then expressed as
\begin{align}
    \hat{\mathbf{s}}_{k,u}
        = \mathbf{U}_{k,u}^H \mathbf{y}_k
        = \sum_{v=1}^{N_u}
        \mathbf{U}_{k,u}^H \bm{\mathcal{H}}_{k,v}
        \mathbf{V}_{k,v} \mathbf{s}_{k,v}
        + \mathbf{U}_{k,u}^H \mathbf{n}_k. \label{eqSybDet}
\end{align}

The noise model accounts for quantum projection noise (QPN), photon shot noise (PSN), and thermal noise (ITN) \cite{Wang:26JSAC,Fancher:21TQE,Kasap:13Person}. Their respective noise powers are given by
\begin{align}
    \sigma_{\mathrm{QPN},k}^2
        =& \varsigma_k \mathrm{BW}_k
        \frac{\hbar^2 (\Gamma_{\mathrm{NAT}} + \Gamma_{\mathrm{BBR}})}
        {\tilde{\mu}_{\mathrm{RF},k}^2 N_0 \Upsilon_1 \Upsilon_2}, \\
    \sigma_{\mathrm{PSN},k}^2
        =& 2 q_e \frac{q_e \eta}{\hbar \omega_p}
        \mathrm{BW}_k P_k, \\
    \sigma_{\mathrm{ITN},k}^2
        =& k_B T \mathrm{BW}_k G_{\mathrm{LNA}},
\end{align}
where $\mathrm{BW}_k$ denotes the bandwidth of subcarrier $k$.
The parameters $\Gamma_{\mathrm{NAT}}$ and $\Gamma_{\mathrm{BBR}}$ denote the natural dephasing rate and the dephasing rate induced by blackbody radiation, respectively.
The parameters $\Upsilon_1$ and $\Upsilon_2$ denote the population rate and the volume occupied by the atoms, respectively.
The total noise power of the LIFT-RAR is then expressed as
\begin{align}
    \sigma_k^2
        = \frac{1}{2}
        \left(
        \sigma_{\mathrm{QPN},k}^2
        + \sigma_{\mathrm{PSN},k}^2
        + \sigma_{\mathrm{ITN},k}^2
        \right).
\end{align}
The noise vector is modeled as complex additive white Gaussian noise, with
$\mathbf{n}_k \sim \mathcal{CN}(\mathbf{0},\sigma_k^2\mathbf{I})$ \cite{Wang:26JSAC,Zhu:26TWC}.

\subsection{Achievable Rate}
The proposed wideband transmission scheme trades spatial resources for frequency resources. The loss in array gain leads to a degradation in spectral efficiency. In what follows, we derive a theorem to characterize the tradeoff between the available bandwidth and the achievable rate of LIFT-RAR. Since the performance in multiuser scenarios depends on the precoding algorithm employed, we restrict our derivation here to the single-user case. In addition, to ensure the generality of the discussion, we no longer impose the restriction that one vapor cell corresponds to one frequency band.

\begin{thm} \label{thmRTH}
    Evenly allocate $N_c$ vapor cells among $N_f$ mutually non-interfering frequency bands, each of bandwidth BW, where $N_f$ is a positive integer divisor of $N_c$. The transmit power $\mathcal{P}_u$ is also evenly allocated among the bands. Assume that the effective channel power gains are identical across all vapor cells, i.e., $\| \bm{\mathcal{H}}_{k,u} \mathbf{v}_{k,u} \|^2 = g_c, \forall k \in \{1,\cdots,N_c\}$, where $\mathbf{v}_{k,u}$ is the unit-power precoding vector. The aggregate achievable rate across the $N_f$ bands is given by
    \begin{align}
        \mathsf{R}(N_f)
            = N_f \mathrm{BW} \cdot \log_2 \left(1 + \frac{\Gamma_{c}}{N_f^2} \right), \label{eq:t2en-rate}
    \end{align}
    where $\Gamma_{c} \triangleq N_c \mathcal P_u g_{\mathrm c} / \sigma^2$.
    For every fixed feasible $N_f > 1$, there exists a unique positive threshold SNR $\Gamma_{\mathrm{th}}$ satisfying
    \begin{align}
        N_f \ln \left( 1 + \frac{\Gamma_{\mathrm{th}}}{N_f^2} \right)
            = \ln (1 + \Gamma_{\mathrm{th}}). \label{eq:t2en-threshold}
    \end{align}
    When the current SNR $\Gamma_c$ exceeds the threshold $\Gamma_{\mathrm{th}}$, the achievable rate of LIFT-RAR is higher than that of the single-band reception scheme, i.e., 
    \begin{align}
        \Gamma_{c} \geq \Gamma_{\mathrm{th}}
            \Longleftrightarrow \mathsf{R}(N_f) \geq \mathsf{R}(1).
    \end{align}
\end{thm}
\begin{IEEEproof}
    The proof can be found in Appendix \ref{apxRTh}.
\end{IEEEproof}

\begin{crl} \label{crl:t2en-optimal}
    For fixed $N_c$ and $\Gamma_{c}$, the maximizer of Eq. \eqref{eq:t2en-rate} over the number of frequency bands $N_f \in [1,N_c]$ is
    \begin{equation}
        N_f^\star
            =\min\left\{N_c,\max\left\{1, \sqrt{\Gamma_{c}/x_0}\right\}\right\}, \label{eq:t2en-optimal-count}
    \end{equation}
    where $x_0$ is the unique positive solution of $\ln(1 + x_0) = 2x_0 / (1 + x_0)$. The optimal feasible count is obtained by
    comparing the closest integer on either side of $N_f^\star$.
\end{crl}
\begin{IEEEproof}
    The derivative of Eq. \eqref{eq:t2en-rate} with respect to $N_f$ yields
    \begin{align}
        \dot{\mathsf{R}}(N_f) \!
            =& \frac{\partial \mathsf{R}(N_f)}{\partial N_f}
            =  \! \frac{\mathrm{BW}}{\ln 2} \left[ \ln \left( 1 \!+\! \frac{\Gamma_c}{N_f^2} \right) \!-\! \frac{2\Gamma_c}{N_f^2 \!+\! \Gamma_c} \right]\!. 
        %     \\
        % \ddot{\mathsf{R}}(N_f) \!
        %     =& \frac{\partial^2 \mathsf{R}(N_f)}{\partial N_f^2}
        %     = \frac{-2 \Gamma_c \mathrm{BW} (N_f^2 - N_f + \Gamma_c)}{\ln 2 (N_f^2 + \Gamma_c)^2}.
    \end{align}
    Defining $x \triangleq \Gamma_c / N_f^2$ and using the derived properties of $\dot{\mathsf{R}}(x)$ together with its endpoint values, we conclude that $\dot{\mathsf{R}}(x) < 0$ on $(0,x_0)$ and $\dot{\mathsf{R}}(x) > 0$ on $(x_0,+\infty)$, where $x_0$ is the unique positive solution of $\ln(1 + x_0) = 2x_0 / (1 + x_0)$. Since $x$ and $N_f$ are inversely proportional, it follows that $\mathsf{R}(N_f)$ attains its maximum at $N_f = \sqrt{\Gamma_c / x_0}$. Restricting this maximum point to the feasible interval $[1, N_c]$ completes the proof.
\end{IEEEproof}

\section{Precoding Design} \label{secPcd}
In this section, we investigate precoding and optimization for LIFT-RAR. We first formulate the weighted sum spectral efficiency (SE) maximization problem. We then develop an alternating optimization method to jointly design the precoder and combiner. Finally, we summarize the proposed Space-frequency Weighting with Adam-based Precoding (SWAP) algorithm for joint precoder, combiner, and LO optimization.

\subsection{Spectral Efficiency Maximization}
From Eq. \eqref{eqSigMdl}, the covariance matrix of the received signal is given by
\begin{align}
    \mathbf{R}_k
        = \sum_{u=1}^{N_u} \bm{\mathcal{H}}_{k,u} \mathbf{V}_{k,u}\mathbf{V}_{k,u}^H \bm{\mathcal{H}}_{k,u}^H
            + \sigma_k^2\mathbf{I}. \label{eqRk}
\end{align}
The interference and noise covariance matrix for the $u$-th UE on subcarrier $f_k$ is then expressed as
\begin{align}
    \mathbf{R}_{k,u}
        = \mathbf{R}_k
        - \bm{\mathcal{H}}_{k,u}
        \mathbf{V}_{k,u}\mathbf{V}_{k,u}^H
        \bm{\mathcal{H}}_{k,u}^H.
\end{align}
With Gaussian signaling and multiuser interference treated as noise, the achievable SE of the $u$-th UE on subcarrier $f_k$ is
\begin{align}
    \mathrm{SE}_{k,u}
        = \log_2 \det\left( \mathbf{I} + \mathbf{R}_{k,u}^{-1} \bm{\mathcal{H}}_{k,u} \mathbf{V}_{k,u}\mathbf{V}_{k,u}^H \bm{\mathcal{H}}_{k,u}^H \right).
\end{align}
Let $\alpha_{k,u} \in [0,1)$ denote the SE weight assigned to the $u$-th UE on subcarrier $f_k$. The weighted sum SE maximization problem is formulated as
\begin{align}
    \underset{\mathbf{E}_{\mathrm{LO}},\,\{\mathbf{V}_{k,u}\}}{\max}
    \quad
        & \mathrm{SE}
        = \sum_{k=1}^{N_f}\sum_{u=1}^{N_u}
        \alpha_{k,u}\mathrm{SE}_{k,u}, \nonumber \\
    \mathrm{s.t.}\quad
        & \trace{\mathbf{V}_{k,u}\mathbf{V}_{k,u}^H}
        \leq \mathcal{P}_{k,u}, \quad \forall k,u.
        \label{eqWSEM}
\end{align}

In the LIFT-RAR architecture, subcarriers are associated with their corresponding vapor cells. The weights $\alpha_{k,u}$ in Eq. \eqref{eqWSEM} specify the relative priorities assigned to transmissions on these spatial and frequency resource blocks. The sensitivity of LIFT-RAR to specific subcarriers can be adjusted by tailoring the distribution of LO signal strengths. We now present the precoding design for LIFT-RAR.

\subsection{SWAP Method}

Following the weighted minimum mean square error (WMMSE) framework in \cite{Shi:11TSP}, we introduce receive combining matrices $\mathbf{U}_{k,u}$ and positive definite auxiliary weight matrices $\mathbf{W}_{k,u}$ to obtain an equivalent formulation:
\begin{align}
    \underset{
        \mathbf{E}_{\mathrm{LO}},\mathbf{V},\mathbf{U},\mathbf{W}}{\min}
    \quad
        & \mathcal{F} \!
        = \sum_{k,u} \alpha_{k,u} \left[\trace{\mathbf{W}_{k,u}\mathbf{E}_{k,u}} \!-\! \ln\det(\mathbf{W}_{k,u}) \right], \nonumber \\
    \mathrm{s.t.}\quad
        & \trace{\mathbf{V}_{k,u}\mathbf{V}_{k,u}^H}
        \leq \mathcal{P}_{k,u}, \mathbf{W}_{k,u}\succ\mathbf{0},
        \forall k,u. \label{eqF}
\end{align}
For a fixed LO configuration, this formulation is convex in each of the precoder, combiner, and auxiliary weight blocks when the remaining blocks are held fixed, enabling alternating optimization.

In Eq. \eqref{eqF}, $\mathbf{E}_{k,u}$ is the mean square error (MSE) matrix associated with the symbol estimate in Eq. \eqref{eqSybDet}, given by
\begin{align}
    \mathbf{E}_{k,u}
        =& \mathbb{E}\left[
        (\hat{\mathbf{s}}_{k,u}-\mathbf{s}_{k,u})
        (\hat{\mathbf{s}}_{k,u}-\mathbf{s}_{k,u})^H
        \right] \nonumber \\
        =& \mathbf{I} \!
        + \! \mathbf{U}_{k,u}^H\mathbf{R}_k\mathbf{U}_{k,u}
        \! - \! \mathbf{U}_{k,u}^H
        \bm{\mathcal{H}}_{k,u}\mathbf{V}_{k,u}
        \! - \! \mathbf{V}_{k,u}^H
        \bm{\mathcal{H}}_{k,u}^H\mathbf{U}_{k,u}.
        \label{eqEku}
\end{align}
For fixed precoders and LO signals, minimization with respect to $\mathbf{U}_{k,u}$ yields the linear minimum mean square error (LMMSE) combiner:
\begin{align}
    \mathbf{U}_{k,u}
        = \mathbf{R}_k^{-1}
        \bm{\mathcal{H}}_{k,u}\mathbf{V}_{k,u}.
        \label{eqUUp}
\end{align}
Minimization with respect to $\mathbf{W}_{k,u}$ gives
$\mathbf{W}_{k,u}=\mathbf{E}_{k,u}^{-1}$.
With the LMMSE combiner in Eq. \eqref{eqUUp}, the auxiliary weight update becomes
\begin{align}
    \mathbf{W}_{k,u}
        = \mathbf{E}_{k,u}^{-1}
        = \left(
        \mathbf{I}
        - \mathbf{U}_{k,u}^H
        \bm{\mathcal{H}}_{k,u}\mathbf{V}_{k,u}
        \right)^{-1}. \label{eqWUp}
\end{align}

With the LO signals, combiners, and auxiliary weights fixed, the precoder update is obtained by solving a convex quadratically constrained quadratic program (QCQP). Applying the KKT conditions yields
\begin{align}
    \mathbf{V}_{k,u}
        =& \alpha_{k,u} \!
        \left( \!
        \xi_{k,u}\mathbf{I}
        \!+\! \bm{\mathcal{H}}_{k,u}^H
        \mathbf{F}_k\bm{\mathcal{H}}_{k,u} \!
        \right)^{-1} \!\!
        \bm{\mathcal{H}}_{k,u}^H
        \mathbf{U}_{k,u}\mathbf{W}_{k,u},
        \label{eqVUp} \\
    \mathbf{F}_k
        =& \sum_{v=1}^{N_u}
        \alpha_{k,v}
        \mathbf{U}_{k,v}\mathbf{W}_{k,v}\mathbf{U}_{k,v}^H,
\end{align}
where the Lagrange multiplier $\xi_{k,u}\geq 0$ is chosen to satisfy the transmit power constraint and the complementary slackness condition
\begin{align}
    \xi_{k,u}
    \left[
        \trace{\mathbf{V}_{k,u}\mathbf{V}_{k,u}^H}
        - \mathcal{P}_{k,u}
    \right]
    = 0.
\end{align}

\subsection{Optimization of LO signal}
Once the precoding and combiner matrices are fixed, the LO signal can be optimized using a gradient-based optimizer. Considering the memory effects of the RAR and the strong sparsity of the CDL channel model in the angle-delay domain, we employ the Adam algorithm \cite{Kingma:15ICLR} for LO optimization. 

To this end, we first compute the gradient of the objective function $\mathcal{F}$ with respect to $\tilde{\Omega}_{\mathrm{LO},k}$. For notational simplicity, we denote $\partial/\partial \tilde{\Omega}_{\mathrm{LO},k}$ by $\partial_k$. According to Eq. (\ref{eqF}) and (\ref{eqEku}), we have
\begin{align}
    \partial_k \mathcal{F}
        = \sum_{u=1}^{N_u} \alpha_{k,u} \trace{\mathbf{W}_{k,u} \cdot \partial_k \mathbf{E}_{k,u}}, \label{eqFDrv}
\end{align}
with $\partial_k \mathbf{E}_{k,u}$ given by
\begin{align}
    \partial_k \mathbf{E}_{k,u}
        =& \mathbf{U}_{k,u}^H (\partial_k \mathbf{R}_{k}) \mathbf{U}_{k,u} 
            - \mathbf{U}_{k,u}^H (\partial_k \bm{\mathcal{H}}_{k,u}) \mathbf{V}_{k,u} \nonumber \\
           &- \mathbf{V}_{k,u}^H (\partial_k \bm{\mathcal{H}}_{k,u}^H) \mathbf{U}_{k,u}.
\end{align}
Substituting Eq. (\ref{eqRk}) and (\ref{eqH}), the derivative $\partial_k \mathbf{R}_{k}$ is expressed as
\begin{align}
    \partial_k \mathbf{R}_{k}
        =& \sum_{u=1}^{N_u} \left[ (\partial_k \bm{\mathcal{H}}_{k,u}) \mathbf{V}_{k,u} \mathbf{V}_{k,u}^H \bm{\mathcal{H}}_{k,u}^H \right. \nonumber \\
         &\left. + \bm{\mathcal{H}}_{k,u} \mathbf{V}_{k,u} \mathbf{V}_{k,u}^H (\partial_k \bm{\mathcal{H}}_{k,u}^H) \right] + \partial_k \sigma_k^2 \mathbf{I},
\end{align}
where
\begin{align}
    \partial_k \bm{\mathcal{H}}_{k,u}
        =& \partial_k\varsigma_k \cdot \mathbf{A}_k \bm{\Xi}_k \bm{\Psi}_u, \\
    \partial_k \sigma_k^2
        =& \partial_k\varsigma_k \cdot B_k \frac{\hbar^2 (\Gamma_{\mathrm{NAT}} + \Gamma_{\mathrm{BBR}})}{\tilde{\mu}_{\mathrm{RF},k}^2 N_0 \Upsilon_1 \Upsilon_2}. 
\end{align}
Based on Eq. (\ref{eqRARGain}), we can present the derivative of $\varsigma_k$ as
\begin{align}
    \partial_k\varsigma_k
        = C_k \frac{\tilde{\mu}_{\mathrm{RF}, k}}{\hbar} \ddot{\varrho}(\tilde{\Omega}_{\mathrm{LO}, k}),
\end{align}
where
\begin{align}
    \ddot{\varrho}(x) \!\!
        =& \! \frac{2 \gamma_{21,k} \tilde{\Omega}_{\mathrm{P}, k}}{\tilde{\Omega}_{\mathrm{C}, k}^2 \tilde{\Delta}_{4, k}} \!\! \left[ \! \frac{\tilde{\mathcal{A}}^3(x\!) \!+\! 3x \tilde{\mathcal{A}}^2(x\!) \dot{\tilde{\mathcal{A}}}(x\!)}{(\gamma_{21, k}^2 \!+\! \tilde{\mathcal{A}}^2(x))^2} \!
         -\! \frac{4x \tilde{\mathcal{A}}^4(x\!) \dot{\tilde{\mathcal{A}}}(x)}{(\gamma_{21, k}^2 \!+\! \tilde{\mathcal{A}}^2(x\!)\!)^3} \! \right]\!\!, \\
    \dot{\tilde{\mathcal{A}}}(x)
        =& \partial \tilde{\mathcal{A}}(x) / \partial x 
        = 2 x \tilde{\mathcal{A}}^2(x) / \tilde{\Delta}_{4, k} \tilde{\Omega}_{\mathrm{C}, k}^2. \label{eqADrv}
\end{align}
Combining Eq. (\ref{eqFDrv}) to (\ref{eqADrv}), we may finally obtain the gradient of Eq. (\ref{eqF}) as $\nabla \mathcal{F} = [\partial_{1} \mathcal{F}, \cdots, \partial_{N_f} \mathcal{F}]^T$. With the gradient derived above, the Adam algorithm iteratively updates the Rabi frequencies of LO signals as summarized in Algorithm \ref{algAdam}. 

The Adam algorithm adds only element-wise updates with cost \(\mathcal{O}(N_f)\), while the dominant cost lies in the gradient evaluation. Computing \(\nabla \mathcal{F}\) requires \(\mathcal{O}\bigl(N_f N_u (N_r^2 N_t + N_r N_t S + N_r^2 S)\bigr)\). Therefore, the per-iteration complexity of Adam-based LO optimization is dominated by this gradient term.

The proposed SWAP algorithm is summarized in Algorithm \ref{algSWAP} and its computational complexity is now analyzed. 

For each UE and subcarrier pair \((k,u)\), an \(n\times n\) matrix inversion requires \(\mathcal{O}(n^3)\), while multiplying an \(m\times n\) matrix by an \(n\times p\) matrix requires \(\mathcal{O}(mnp)\). Accordingly, the complexity of computing \(\mathbf{U}_{k,u}\) is \(\mathcal{O}(N_r^3+N_r N_t S+N_r^2 S)\), where the term \(N_r^3\) comes from the inversion of \(\mathbf{R}_k\). The complexity of computing \(\mathbf{W}_{k,u}\) is \(\mathcal{O}(S N_r^2+S^2 N_r+S N_r N_t+S^2 N_t+S^3)\), where the term \(S^3\) comes from the inversion of \(\mathbf{E}_{k,u}\). Once \(\mathbf{F}\) is determined, the complexity of computing \(\mathbf{V}_{k,u}\) is \(\mathcal{O}(N_r^2 N_t+N_t^2 N_r+N_t^3+N_t N_r S+N_t S^2+N_t^2 S)\), where the term \(N_t^3\) comes from the inversion of \(\bigl(\xi_{k,u}\mathbf{I}+\bm{\mathcal{H}}_{k,u}^{H}\mathbf{F}\bm{\mathcal{H}}_{k,u}\bigr)\).

Assume that SWAP performs $N_{\mathrm{out}}$ outer iterations and $N_{\mathrm{in}}$ Adam inner iterations per outer iteration. Under $N_r \gg N_t$, the overall complexity of SWAP is $\mathcal{O}(N_{\mathrm{out}} N_f N_u N_r^2 [N_r + N_{\mathrm{in}}(N_t+S)])$. The dominant term is typically $\mathcal{O}(N_{\mathrm{out}} N_f N_u N_r^3)$.

\begin{algorithm}[!t]
\setstretch{1.35}
\caption{Adam-based LO signal optimization}
\label{algAdam}
\begin{algorithmic}[1]
\REQUIRE Maximum iteration number $t_{\mathrm{max}}$, learning rate $\eta$, exponential decay rates $\beta_1, \beta_2$, numerical stability constant $\epsilon$, convergence threshold $\xi$, initial variable $\bm{\Omega}_0$.
\ENSURE LO signal $\mathbf{E}_{\mathrm{LO}}$.
\STATE $\mathbf{m}_0 \gets \mathbf{0}$, $\mathbf{v}_0 \gets \mathbf{0}$, $t \gets 0$.
\WHILE{$t < t_{\mathrm{max}}$ \textbf{and} $\| \nabla \mathcal{F}(\bm{\Omega}_t) \|_2 > \xi$}
    \STATE Compute gradient $\mathbf{g}_t \gets \nabla \mathcal{F}(\bm{\Omega}_t)$.
    \STATE $\mathbf{m}_{t+1} \gets \beta_1 \mathbf{m}_{t} + (1-\beta_1)\mathbf{g}_t$.
    \STATE $\mathbf{v}_{t+1} \gets \beta_2 \mathbf{v}_{t} + (1-\beta_2)(\mathbf{g}_t \circ \mathbf{g}_t)$.
    \STATE $\hat{\mathbf{m}}_{t+1} \gets \frac{\mathbf{m}_{t+1}}{1-\beta_1^{t+1}}$, $\hat{\mathbf{v}}_{t+1} \gets \frac{\mathbf{v}_{t+1}}{1-\beta_2^{t+1}}$.
    \STATE $\bm{\Omega}_{t+1} \gets \bm{\Omega}_t - \eta \hat{\mathbf{m}}_{t+1} \oslash (\sqrt{\hat{\mathbf{v}}_{t+1}} + \epsilon)$.
    \STATE $t \gets t + 1$.
\ENDWHILE
\STATE Recover $\mathbf{E}_{\mathrm{LO}}$ from $\bm{\Omega}_{t+1}$ via $\tilde{\Omega}_{\mathrm{LO},k} = \frac{\tilde{\mu}_{\mathrm{RF},k}}{\hbar}|E_{\mathrm{LO},k}|$.
\RETURN $\mathbf{E}_{\mathrm{LO}}$.
\end{algorithmic}
\end{algorithm}

\begin{algorithm}[!t]
\setstretch{1.35}
\caption{Space-frequency Weighting with Adam-based Precoding (SWAP)}
\label{algSWAP}
\begin{algorithmic}[1]
\REQUIRE Uplink channel $\bm{\mathcal{H}}_{k,u}$, power constraint $\mathcal{P}_{k,u}$, UE weight $\alpha_{k,u}$.
\ENSURE Precoder $\mathbf{V}_{k,u}$, combiner $\mathbf{U}_{k,u}$, LO signal $\mathbf{E}_{\mathrm{LO}}$.
\STATE Initialize $\mathbf{V}_{k,u}$ under constraint $\trace{\mathbf{V}_{k,u} \mathbf{V}_{k,u}^H} = \mathcal{P}_{k,u}$.
% \STATE $\hat{\mathbf{W}}_{k,u} \gets $.
\WHILE{$\sum |\log_2 \det \mathbf{W}_{k,u} - \log_2 \det \hat{\mathbf{W}}_{k,u}| > \epsilon$}
    \STATE Update $\mathbf{U}_{k,u}$ based on Eq. (\ref{eqUUp}).
    \STATE Update $\mathbf{W}_{k,u}$ based on Eq. (\ref{eqWUp}).
    \STATE Update $\mathbf{V}_{k,u}$ based on Eq. (\ref{eqVUp}).
    \STATE Update $\mathbf{E}_{\mathrm{LO}}$ based on Algorithm \ref{algAdam}.
\ENDWHILE
\RETURN $\mathbf{V}_{k,u}$, $\mathbf{U}_{k,u}$, $\mathbf{E}_{\mathrm{LO}}$.
\end{algorithmic}
\end{algorithm}

\subsection{Performance Analysis}
In the following, we analyze the impact of channel estimation error on the achievable spectral efficiency. To this end, the channel matrix is expressed as $\bm{\mathcal{H}}_{k,u} = \hat{\bm{\mathcal{H}}}_{k,u} + \bm{\Delta}_{k,u}$, where $\hat{\bm{\mathcal{H}}}_{k,u}$ is the estimated CSI and $\bm{\Delta}_{k,u}$ is the estimation error. It is assumed that the estimation error has zero mean and an isotropic covariance, i.e., $\mathbb{E}[\bm{\Delta}_{k,u}|\hat{\bm{\mathcal{H}}}] = \mathbf{0}$ and $\mathbb{E}[\vect{\bm{\Delta}_{k,u}} \vect{\bm{\Delta}_{k,u}}^H|\hat{\bm{\mathcal{H}}}] = \sigma_{k,u}^2 \mathbf{I}$. Consider a Gaussian data source $\mathbf{s}_{k,u} \sim \mathcal{CN}(\mathbf{0}, \mathbf{I}_S)$ whose distribution is independent of the error.

Based on the estimated CSI, an arbitrary precoding algorithm is employed to construct the precoding matrix $\mathbf{V}_{k,u}$ that satisfies the power constraint. Therefore, when the estimated CSI is treated as the perfect channel, the nominal spectral efficiency is defined as
\begin{align}
    \mathrm{SE}_{k,u}^{\mathrm{nom}}
        \triangleq \log_2 \det \left( \mathbf{I} + \mathbf{V}_{k,u}^H \hat{\bm{\mathcal{H}}}_{k,u}^H \hat{\mathbf{R}}_{k,u}^{-1} \hat{\bm{\mathcal{H}}}_{k,u} \mathbf{V}_{k,u} \right),
\end{align}
where $\hat{\mathbf{R}}_{k,u} = \sum_{j \neq u} \hat{\bm{\mathcal{H}}}_{k,j} \mathbf{V}_{k,j}\mathbf{V}_{k,j}^H \hat{\bm{\mathcal{H}}}_{k,j}^H + \sigma_k^2\mathbf{I}$.
\begin{thm} \label{thm:t3en}
    Under the preceding assumptions, an achievable conditional spectral-efficiency lower bound is
    \begin{align}
        \mathrm{SE}_{k,u}^{\mathrm{LB}}
            \triangleq \log_2 \det \left( \mathbf{I} + \mathbf{V}_{k,u}^H \hat{\bm{\mathcal{H}}}_{k,u}^H \overline{\mathbf{R}}_{k,u}^{-1} \hat{\bm{\mathcal{H}}}_{k,u} \mathbf{V}_{k,u} \right),
        \label{eq:t3en-lower}
    \end{align}
    where the conditional covariance matrix is given by $\overline{\mathbf{R}}_{k,u} = \hat{\mathbf{R}}_{k,u} + c_{\Delta,k} \mathbf{I}$. For the same estimated channels and precoders,
    \begin{align}
        \mathrm{SE}_{k,u}^{\mathrm{nom}} - \mathrm{SE}_{k,u}^{\mathrm{LB}}
            \le S\log_2(1+\chi_k), \label{eq:t3en-gap}
    \end{align}
    where $c_{\Delta,k} = \sum_u \sigma_{k,u}^2 \mathrm{Tr}(\mathbf{V}_{k,u} \mathbf{V}_{k,u}^H)$ and $\chi_k = c_{\Delta,k}/\sigma_k^2$.
\end{thm}
\begin{IEEEproof}
    The proof can be found in Appendix \ref{apxSE}.
\end{IEEEproof}

\section{Numerical Results} \label{secNumRes}
In this section, we present numerical results. We first verify magnetic field tuning, single-cell frequency selectivity, and approximation accuracy. We then compare LIFT-RAR with conventional RAR in terms of spectral efficiency and achievable rate, revealing the trade-off between spatial array gain and available bandwidth.

\subsection{Simulation setup}
The vapor cell of LIFT-RAR is filled with Cesium-133 vapor with atomic density $N_0 = 4.89 \times 10^{13} \text{m}^{-3}$. The energy levels are specified as $\ket{1} = \ket{6S_{1/2}, F=4}$, $\ket{2} = \ket{6P_{3/2},F=5}$, $\ket{3} = \ket{47 D_{5/2}}$, and $\ket{4} = \ket{48 P_{3/2}}$. The Rabi frequencies and detunings of coupling laser and LO signal are set as $\Omega_{c} = 2\pi \times 40$ MHz, $\Omega_{\mathrm{LO}} = 2\pi\times 2$ MHz, $\Delta_c = 2\pi\times 10$ kHz, and $\Delta_{\mathrm{LO}} = 2\pi\times 15$ Hz. The length of the vapor cell is set to 2 cm at a temperature of $T = 300$ K. The decay rates of each state are set to be $\gamma_2 = 2\pi\times 5.2$ MHz, $\gamma_3 = 2\pi\times 3.9$ kHz, and $\gamma_4 = 2\pi\times 1.7$ kHz. 
% The natural dephasing rate and black-body radiation induced dephasing rate are set to $\Gamma_{\mathrm{NAT}} = 2 \pi \times 10^3$ and $\Gamma_{\mathrm{bbr}} = 2 \pi \times 10^3$.
The LNA gain is set to be 30 dB. The transition dipole moments for the probe and RF transitions are set to be $\mu_p = 1.06 \times 10^{-29}$ C$\cdot$m and $\mu_{\mathrm{RF}} = 7.85 \times 10^{-26}$ C$\cdot$m.

For multi-user MIMO uplink communications, we adopt the 3GPP CDL channel model with 2 scattering clusters, each containing 20 rays, resulting in a total of 40 multipath components. The LIFT-RAR receives uplink signals from two UEs with $N_t = 3$ Tx antennas under SDMA.

\subsection{Performance of LIFT-RAR}
\begin{figure}[!t]
    \centering
    \includegraphics[width=.9\columnwidth]{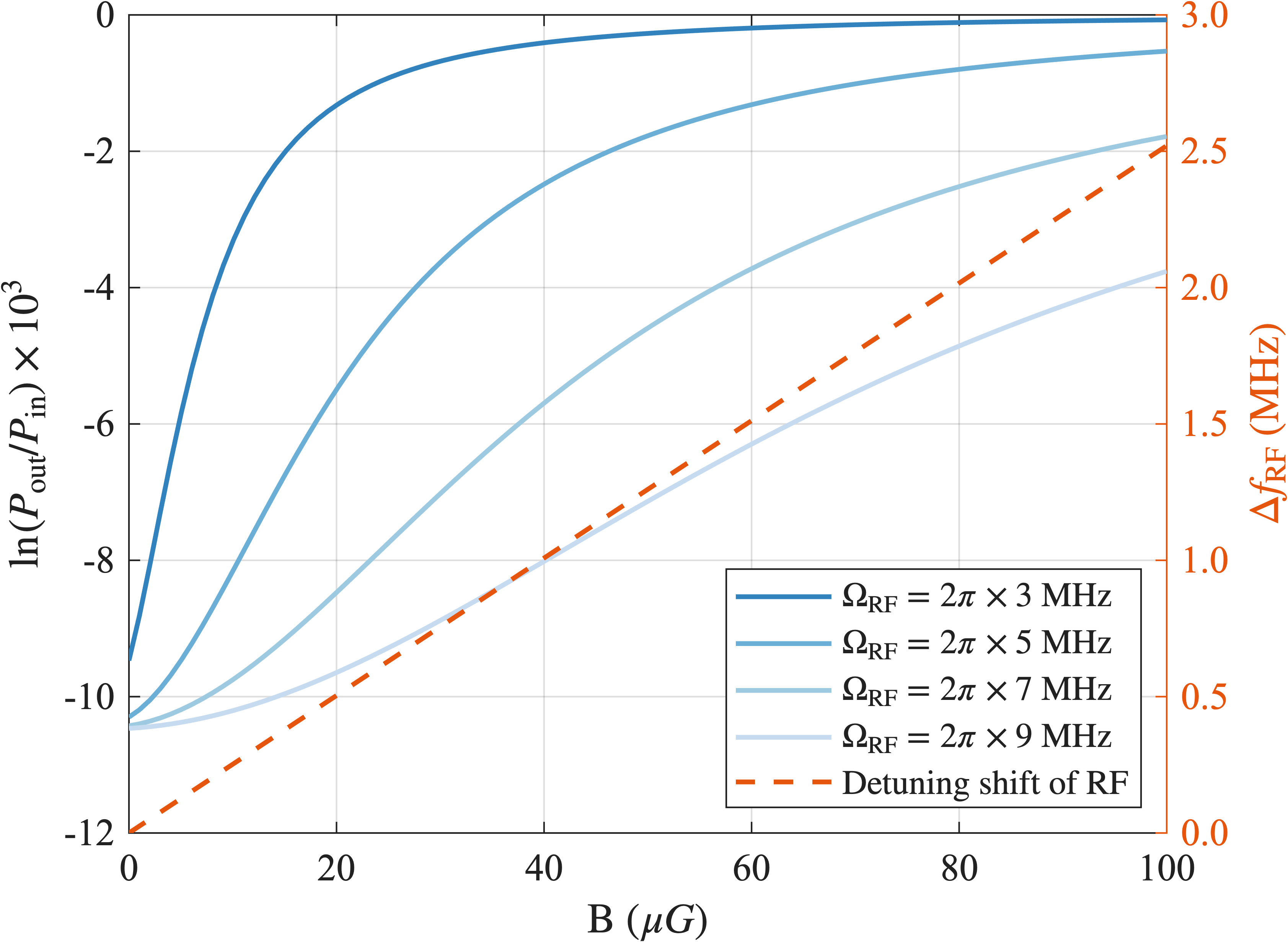}
    \caption{Effect of the external magnetic field on the Rydberg atomic receiver. Logarithmic transmission ratio versus magnetic field intensity under different RF Rabi frequencies, together with the corresponding RF detuning shift $\Delta f_{\mathrm{RF}} = f_{\ket{4}} - f_{\ket{3}}$.}
    \label{figZeeman}
\end{figure}

As analyzed in Sec. \ref{secMdlQnt}, the magnetic field induces Zeeman shifts in the relevant atomic energy levels, thereby changing the associated optical and RF transition frequencies. To more clearly demonstrate the impact of the external magnetic field intensity on RF signal reception, the probe and coupling lasers are tuned in the simulation to hold $\Delta_p$ and $\Delta_c$ constant, while the RF signal transmission frequency remains unadjusted. Based on this setup, Fig. \ref{figZeeman} illustrates the relationship between the logarithmic transmission ratio and the applied magnetic field intensity under different RF Rabi frequencies. As the magnetic field increases, the transmission ratio exhibits a rapid initial rise followed by a gradual saturation, and a higher RF Rabi frequency leads to a steeper initial growth. Furthermore, the RF detuning shift increases linearly with the magnetic field intensity. These results verify that the resonant frequency of the atomic receiver can be effectively tuned by adjusting the external magnetic field, providing a physical foundation for the space-frequency resource mapping in the LIFT-RAR architecture.

\begin{figure}[!t]
    \centering
    \includegraphics[width=.9\columnwidth]{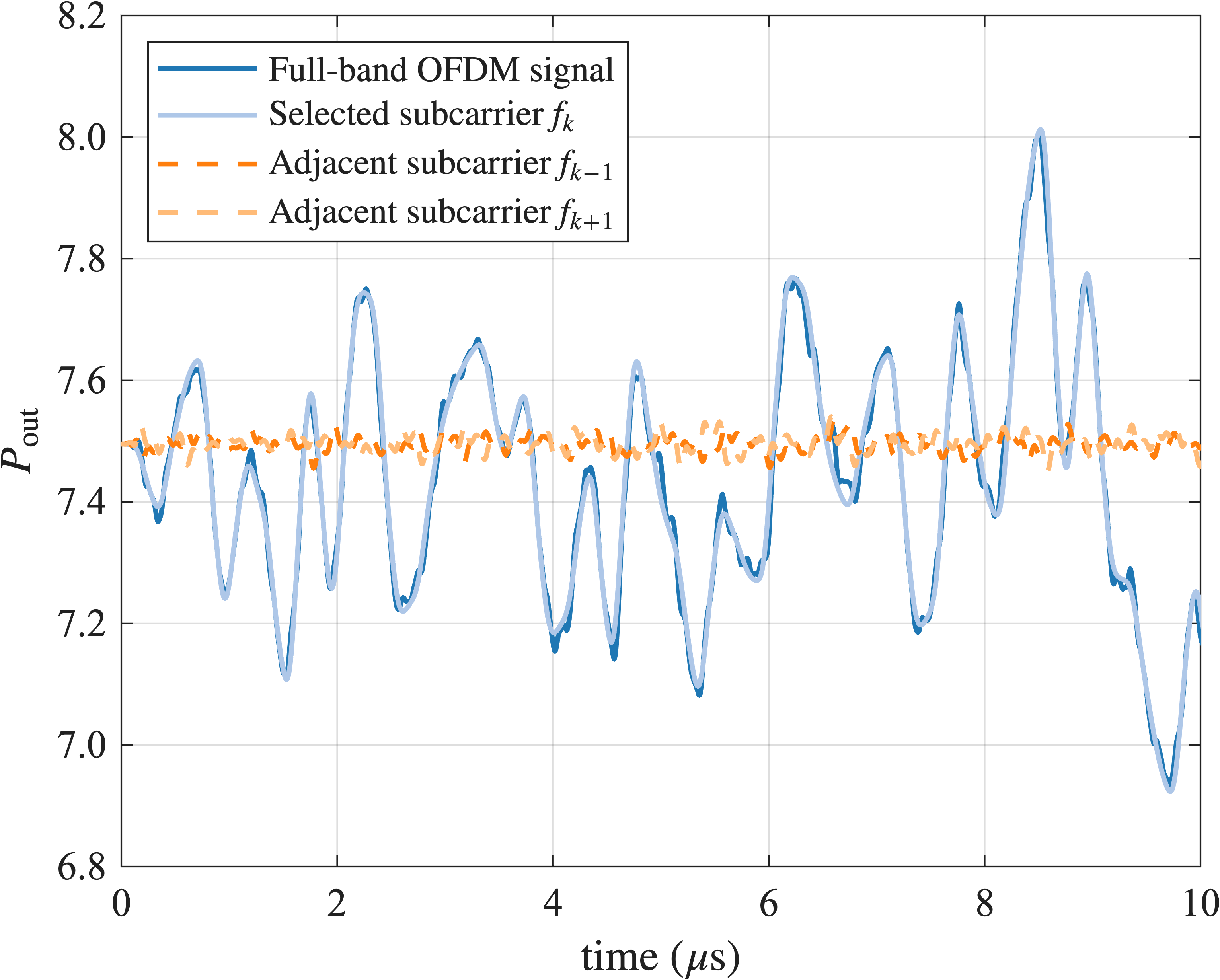}
    \caption{Time-domain output response of a single vapor cell under full-band OFDM and subcarrier-selective excitation. The cell response to the selected subcarrier closely matches its response to the full OFDM waveform, indicating suppression of the tested adjacent subcarriers.}
    \label{figNumOFDM}
\end{figure}
To verify the narrowband filtering characteristics of a single vapor cell in the space and frequency domain, we feed the RAR with either the full band OFDM signal or only a specific subcarrier signal, and numerically solve Eq. (\ref{eqMaster}) to observe the output response of the RAR in the time domain. In the transmission, 16 QAM modulation is adopted with a subcarrier spacing of 10 MHz. As illustrated in Fig. \ref{figNumOFDM}, the results show that the output of the selected subcarrier accurately tracks the dynamic variations of the full band signal, while the outputs of the adjacent subcarriers remain relatively flat. This confirms that the atomic antennas based on space and frequency processing possess excellent frequency selectivity, effectively suppressing out of band interference and thereby supporting the parallel reception of multicarrier signals.

\begin{figure}[!t]
    \centering
    \includegraphics[width=.9\columnwidth]{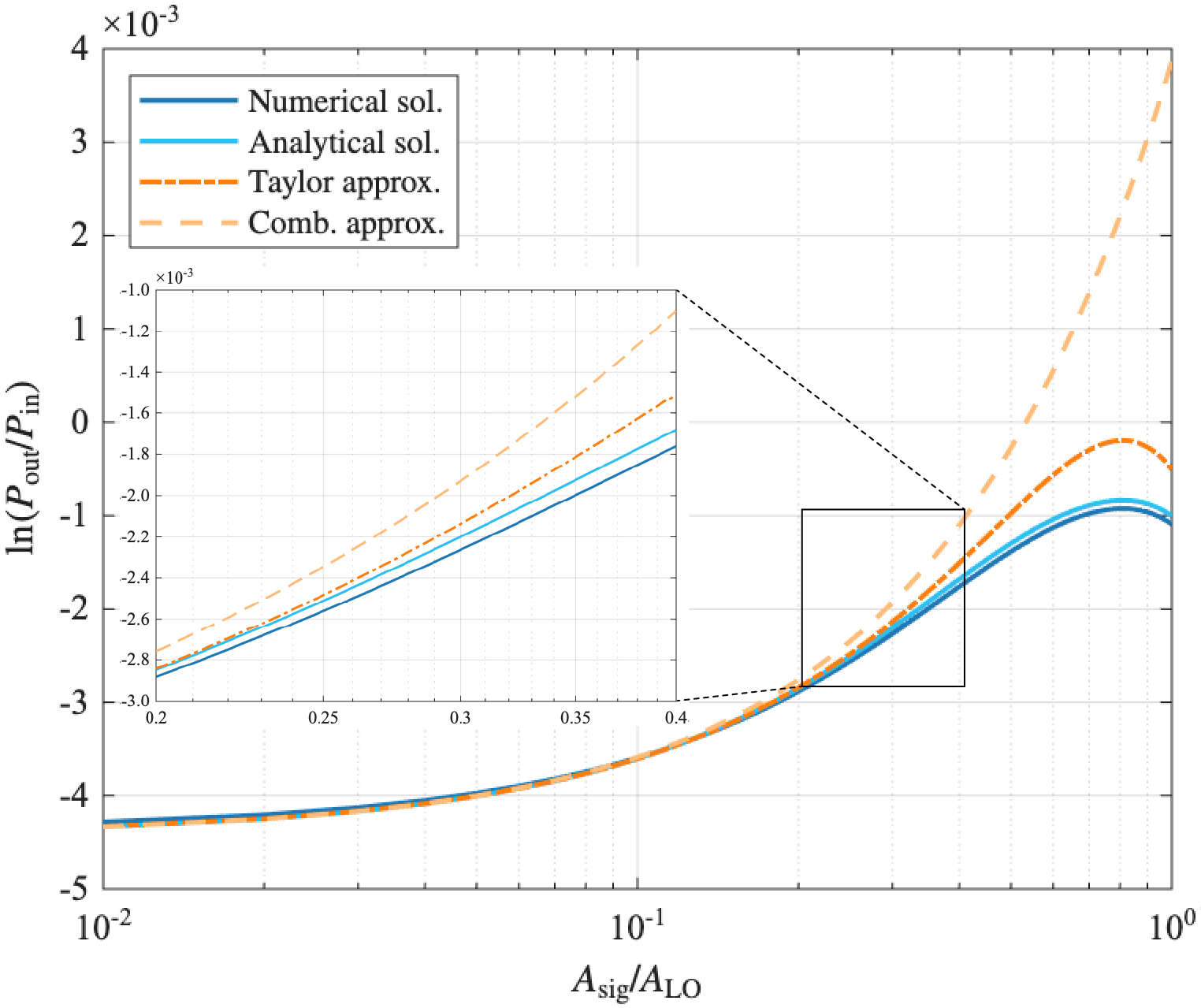}
    \caption{Accuracy comparison of different methods for solving the atomic response. The numerical solution, analytical solution, Taylor approximation, and combined approximation are compared as functions of the signal amplitude ratio.}
    \label{figApprox}
\end{figure}
Fig. \ref{figApprox} evaluates the accuracy of different methods for solving the atomic response. Specifically, the numerical solution (Numerical sol.) is obtained by numerically solving the master equation given by Eq. (\ref{eqMaster}). The analytical solution (Analytical sol.) is provided by the closed-form solution of Eq. (\ref{eqRho21}). The Taylor approximation (Taylor approx.) is derived by applying a first-order Taylor expansion to the closed-form solution according to Eq. (\ref{eqFApx}). The combined approximation (Comb. approx.) is the final estimation expression adopted in this work. The numerical and analytical solutions exhibit excellent agreement across the entire range, validating the correctness of the theoretical derivation. 
The Taylor approximation is accurate at low signal intensities and exhibits only minor deviations at high signal intensities, enabling the combined approximation to maintain high accuracy over a broader range of signal intensities.
This provides an important theoretical basis for the design of the linear operating region in the LIFT-RAR system.

\begin{figure}[!t]
    \centering
    \includegraphics[width=.9\columnwidth]{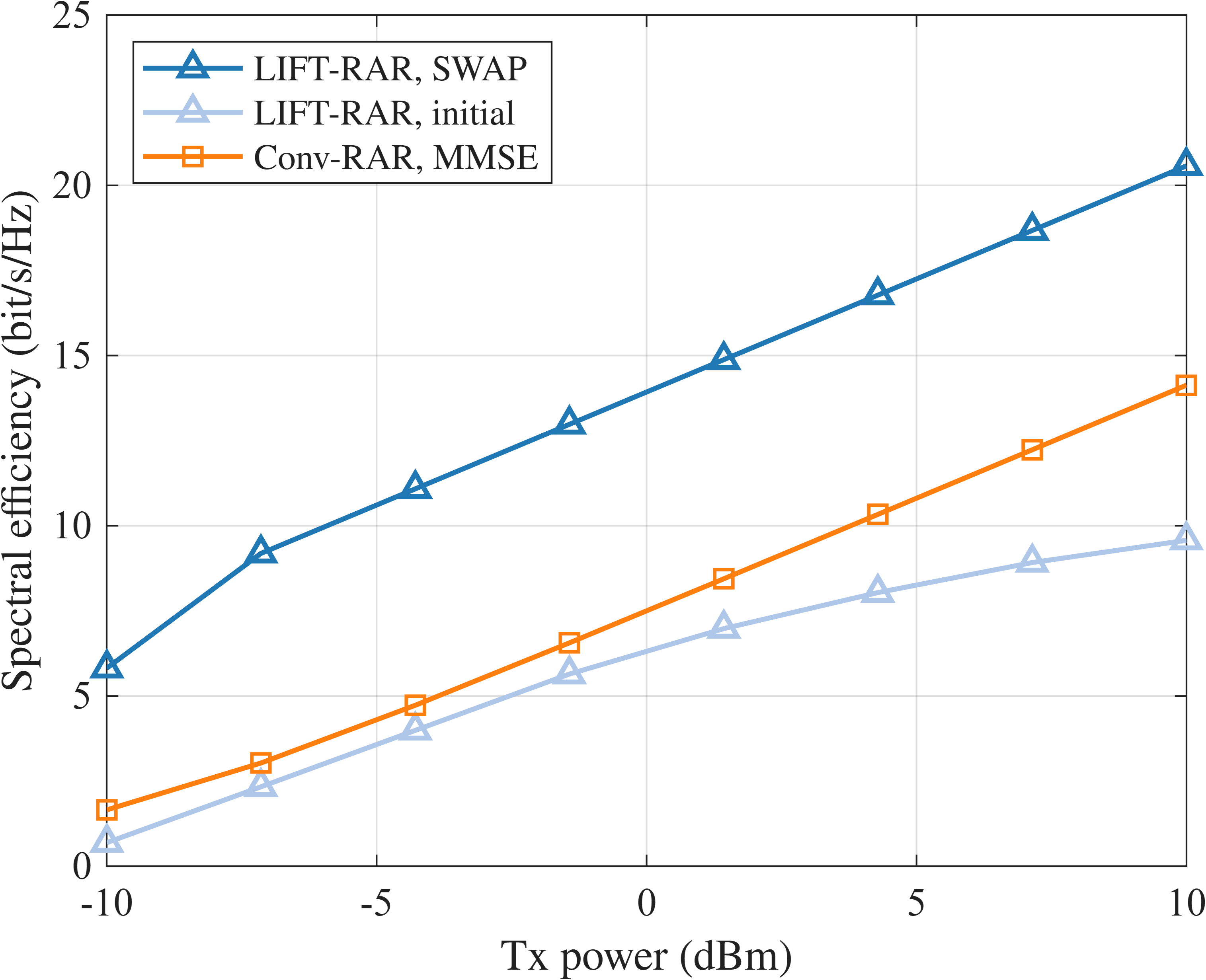}
    \caption{Spectral efficiency versus transmit power for different receiver architectures and precoding schemes under SDMA.}
    \label{figSETxPow}
\end{figure}

To evaluate the performance gain achieved by LIFT-RAR through space-frequency resource balancing, we compare the spectral efficiency and achievable rate of conventional RAR (Conv-RAR) and LIFT-RAR under SDMA. It should be noted that the number of available frequency bands in LIFT-RAR is equal to the number of its vapor cells. Therefore, in SDMA mode, the transmit power of each UE is equally distributed across all frequency bands to ensure that the total transmit power per UE is identical for LIFT-RAR and Conv-RAR.

Fig. \ref{figSETxPow} presents the spectral efficiency versus transmit power for different architectures and algorithms. The spectral efficiency of all schemes improves as the transmit power increases. However, the proposed LIFT-RAR combined with the SWAP algorithm exhibits a significant performance advantage, consistently outperforming the initial LIFT-RAR and the conventional Conv-RAR MMSE schemes. These results indicate that joint space-frequency optimization can effectively enhance the system spectral efficiency, validating the effectiveness of the proposed precoding scheme.

\begin{figure}[!t]
    \centering
    \includegraphics[width=.9\columnwidth]{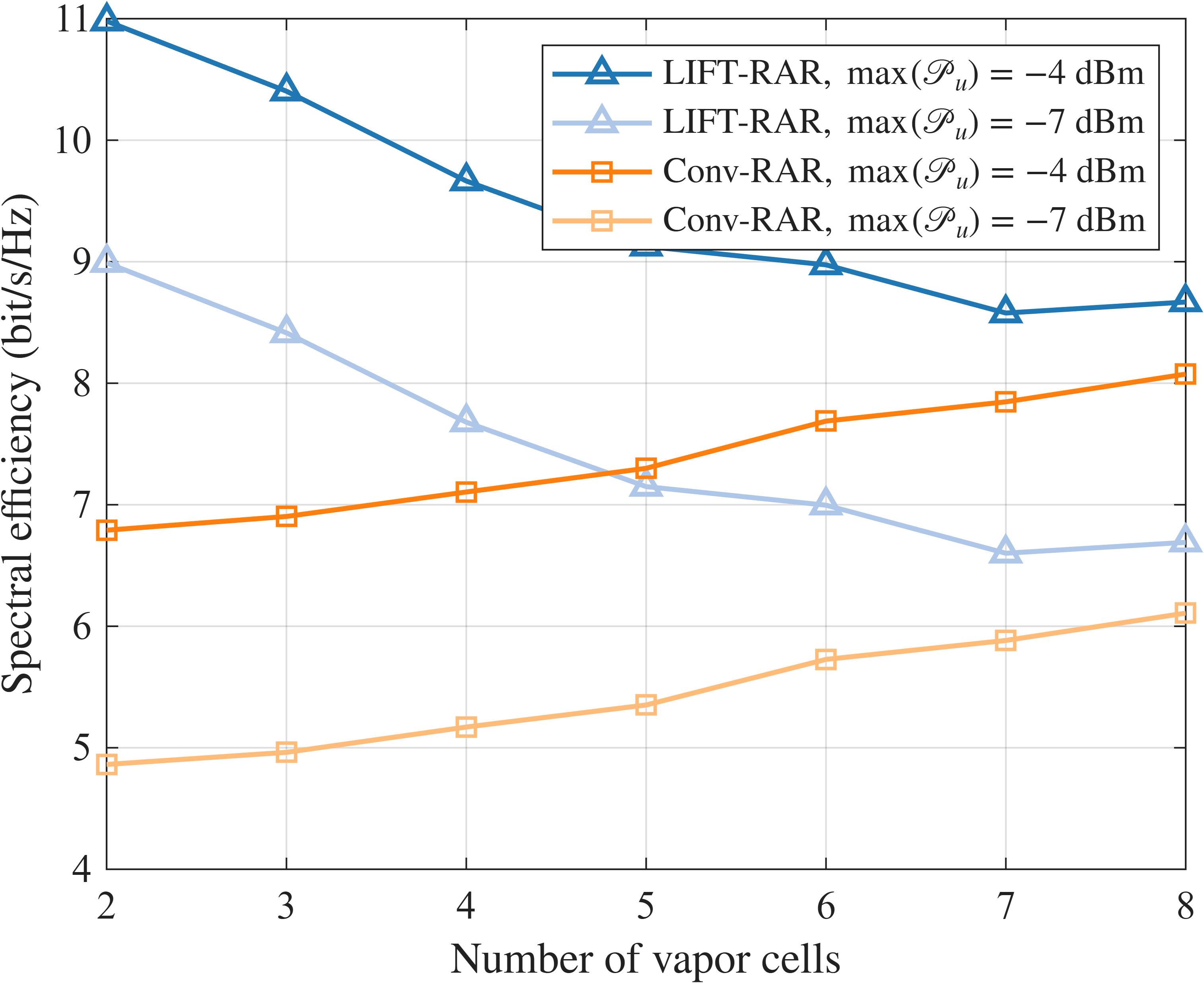}
    \caption{Spectral efficiency versus the number of vapor cells under different maximum transmit power constraints. LIFT-RAR shows a trade-off between array gain and available bandwidth, while Conv-RAR benefits from spatial diversity.}
    \label{figSESDMA}
\end{figure}

Fig. \ref{figSESDMA} analyzes the impact of the number of vapor cells on spectral efficiency. As the number of frequency bands increases, the transmit power of the UE in the LIFT-RAR configuration is dispersed across more bands, leading to a reduction in the SINR within each band. This phenomenon directly manifests as a decrease in the spectral efficiency of LIFT-RAR as the number of vapor cells grows. In contrast, the Conv-RAR scheme, where all cells receive the same frequency band, can fully exploit spatial diversity gain, resulting in a slight increase in spectral efficiency with more vapor cells. This comparison clearly reveals the inherent trade-off between spatial and frequency resources. Ultimately, this loss is an inevitable consequence of LIFT-RAR sacrificing array gain to enhance the available bandwidth.

\begin{figure}[!t]
    \centering
    \includegraphics[width=.9\columnwidth]{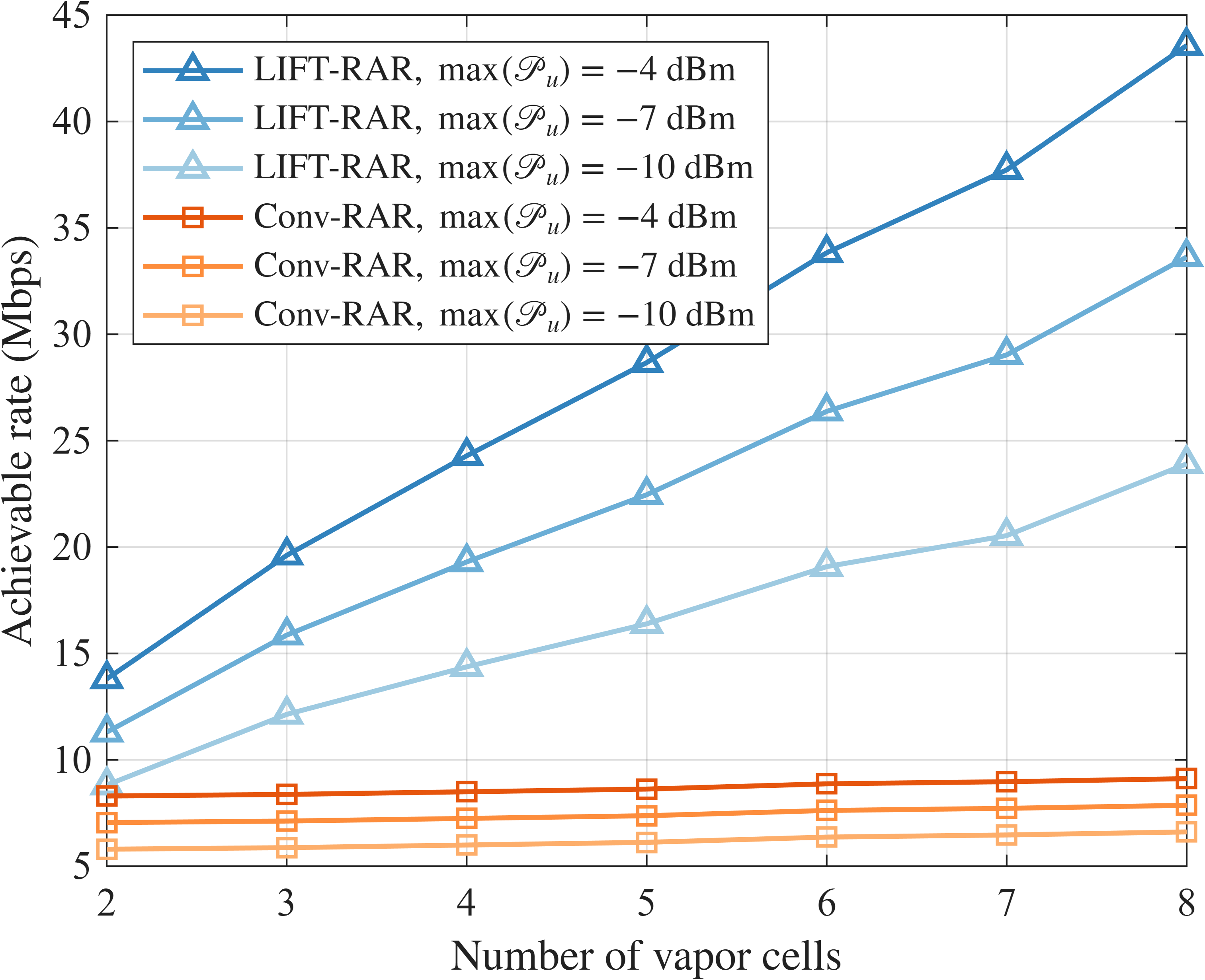}
    \caption{ Achievable rate versus the number of vapor cells under different maximum transmit power constraints. LIFT-RAR exhibits a much higher growth rate than Conv-RAR due to the high-SINR environment of Rydberg atomic receivers.}
    \label{figSRSDMA}
\end{figure}
Fig. \ref{figSRSDMA} illustrates the achievable rate versus the number of vapor cells under different maximum transmit power constraints. The achievable rate of the LIFT-RAR scheme grows approximately linearly with the number of vapor cells and benefits from higher transmit power. In contrast, the achievable rate of the Conv-RAR scheme also increases with the number of vapor cells, while its growth rate is considerably lower than that of LIFT-RAR, and its overall level remains relatively low. A key condition for the LIFT-RAR strategy to surpass Conv-RAR in achievable rate growth lies in the SINR level. Under low SINR, the bandwidth gain obtained by LIFT-RAR can hardly compensate for its loss in array gain. However, the uniqueness of RAR is that its noise level is much lower than that of conventional MIMO, which naturally maintains a high-SINR communication environment. This is an important reason why LIFT-RAR exhibits such significant gains. This result fully demonstrates the great potential of the LIFT-RAR architecture in wideband transmission by trading spatial resources for frequency resources.

\section{Conclusion}\label{secConcl}
This paper proposed LIFT-RAR, a wideband transmission architecture for Rydberg atomic receivers that leverages integrated field tuning. By applying bias magnetic fields and configuring a spatial gradient magnetic field, the resonant frequencies of multiple vapor cells are shifted via the Zeeman effect, enabling the atomic antennas to act as space-frequency processors for parallel wideband signal reception. We developed a signal transmission model incorporating fluorescence detection under multiple magnetic biases, which establishes an analytical mapping from the incident wideband signal to the fluorescence response of each vapor cell. A precoding scheme tailored to the space-frequency characteristics of the multi-cell array was further designed to support OFDM transmission. The simulation results reveal the inherent trade-off between spatial array gain and available bandwidth. By exploiting the low-noise nature of Rydberg atomic receivers, LIFT-RAR can effectively compensate for this trade-off and achieve substantial performance improvements over conventional RAR. 
% Future work will extend the proposed architecture to time-varying magnetic fields, AFDM and OTFS waveforms, and experimental validation in practical scenarios.

\appendices
\section{Proof of Theorem \ref{thmApxErr}} \label{apxApxErr}
We first derive the error bound for the amplitude approximation given in Eq. \eqref{eqLApx}. For notational convenience, we denote $z_k = E_{\mathrm{sig}, k} e^{-\jmath\arg(E_{\mathrm{LO}, k})}$. Define the residual of the amplitude approximation as
\begin{align}
    e_{\mathrm{amp}} \!
        &\triangleq \! |E_{\mathrm{LO},k} + E_{\mathrm{sig},k}| - |E_{\mathrm{LO},k}| - \real{z_k} \nonumber \\
        &= \! |A_{\mathrm{LO},k} + z_k| - A_{\mathrm{LO},k} - \real{z_k} \nonumber \\
        &= \! \frac{\imag{z_k}^2}{ |A_{\mathrm{LO},k} + z_k| \!+\! A_{\mathrm{LO},k} \!+\! \real{z_k}}. \label{eqEAmp}
\end{align}
Since $-\real{z_k} \le |z_k| \le A_{\mathrm{max},k}$,
\begin{align}
    A_{\mathrm{LO},k} - A_{\mathrm{max},k} \le A_{\mathrm{LO},k} - |z_k| \le A_{\mathrm{LO},k} + \real{z_k}.
\end{align}
Consequently,
\begin{align}
    e_{\mathrm{amp}}
        \le \frac{\imag{z_k}^2}{2(A_{\mathrm{LO},k} + \real{z_k})}
        \le \frac{|z_k|^2}{2(A_{\mathrm{LO},k} - A_{\mathrm{max},k})}. \label{eqBndAmp}
\end{align}

Next, consider the Taylor approximation of the atomic response. Denote the change in the Rabi frequency induced by $E_{\mathrm{sig},k}$ as $\Delta\tilde{\Omega}_k \triangleq \tilde{\mu}_{\mathrm{RF},k}(|A_{\mathrm{LO},k} + z_k| - A_{\mathrm{LO},k})/\hbar$. By Taylor's theorem, there exists a point $x_{\varrho,k} \in [\tilde{\Omega}_{\mathrm{LO},k}, \tilde{\Omega}_{\mathrm{LO},k} + \Delta\tilde{\Omega}_k]$ such that the remainder of the first-order Taylor expansion can be expressed as
\begin{align}
    e_{\mathrm{Taylor}}
        = \frac12\ddot{\varrho}(x_{\varrho,k}) \cdot (\Delta\tilde{\Omega}_k)^2.
\end{align}
Taking into account $|\Delta\tilde{\Omega}_k| \leq \tilde{\mu}_{\mathrm{RF},k}|z_k| / \hbar$, the remainder is bounded by
\begin{align}
    |e_{\mathrm{Taylor}}| 
        \leq \frac{\| \ddot{\varrho} \|_{\infty}}{2} |\Delta\tilde{\Omega}_k|^2
        \leq \frac{\tilde{\mu}_{\mathrm{RF},k}^2 \| \ddot{\varrho} \|_{\infty}}{2\hbar^2} |z_k|^2. \label{eqBndTay}
\end{align}

Finally, substituting Eq. \eqref{eqEAmp} into the Taylor expansion gives the combined residual as
\begin{align}
    e_{\varrho,k}
        = \frac{\tilde{\mu}_{\mathrm{RF},k}}{\hbar} \dot{\varrho}(\Omega_{\mathrm{LO}, k}) e_{\mathrm{amp}} + e_{\mathrm{Taylor}}.
\end{align}
Using Eq. \eqref{eqBndAmp} and \eqref{eqBndTay}, we obtain
\begin{align}
    |e_{\varrho,k}|
        &\leq \frac{\tilde{\mu}_{\mathrm{RF},k}}{\hbar} |\dot{\varrho}(\Omega_{\mathrm{LO}, k}) e_{\mathrm{amp}}| + |e_{\mathrm{Taylor}}| \nonumber \\
        &\leq \!\! \left[ \frac{\tilde{\mu}_{\mathrm{RF},k}|\dot{\varrho}(\tilde{\Omega}_{\mathrm{LO},k})|}{2\hbar(A_{\mathrm{LO},k} \!-\! A_{\mathrm{max},k})} \!+\! \frac{\tilde{\mu}_{\mathrm{RF},k}^2\| \ddot{\varrho} \|_{\infty}}{2\hbar^2} \right] \!\! |E_{\mathrm{sig},k}|^2.
\end{align}
Hence, Theorem \ref{thmApxErr} is proved. $\hfill\IEEEQED$

\section{Proof of Theorem \ref{thmRTH}} \label{apxRTh}
Since $g_c$ denotes the channel gain of a single vapor cell, the SNR under single-band reception scheme is given by $\Gamma_c$. Under wideband transmission with LIFT-RAR, the SNR becomes $\Gamma_c / N_f^2$. One factor of $N_f$ in the denominator arises from the array gain loss caused by distributing the vapor cells over $N_f$ bands, and the other arises from the splitting of the UE transmit power among the bands.

Based on Eq. \eqref{eq:t2en-rate}, the achievable rate difference between the above two transmission modes is characterized by
\begin{align}
    \Delta_{\mathsf{R}}(\Gamma) \!\!
        \triangleq \!\! \frac{\ln 2}{\mathrm{BW}} [ \mathsf{R}(\!N_f\!) \!-\! \mathsf{R}(\!1\!) ] \!\!
        = \!\! N_f \ln(\! 1 \!+\! \frac{\Gamma}{N_f^2}\!) \!-\! \ln(\! 1 \!+\! \Gamma).
\end{align}
And its first order derivative is expressed as
\begin{align}
    \dot{\Delta}_{\mathsf{R}}(\Gamma)
        = \frac{\partial\Delta_{\mathsf{R}}(\Gamma)}{\partial\Gamma}
        = \frac{N_f}{N_f^2+\Gamma}-\frac{1}{1+\Gamma}.
\end{align}
Thus, $\Delta_{\mathsf{R}}(\Gamma)$ is strictly decreasing on $(0,N_f)$ and strictly increasing on $(N_f,+\infty)$. Considering that $\Delta_{\mathsf{R}}(0) = 0$ and $\lim_{\Gamma \to +\infty} \Delta_{\mathsf{R}}(\Gamma) = +\infty$, $F_{N_f}$ has exactly one positive root, which lies above $N_f$. Hence, Theorem \ref{thmRTH} is proved. $\hfill\IEEEQED$

\section{Proof of Theorem \ref{thm:t3en}} \label{apxSE}
For notational simplicity, let \(\mathbf{D}_{k,u} = \hat{\bm{\mathcal{H}}}_{k,j} \mathbf{V}_{k,j}\) and \(\mathbf{Q}_{k,u} = \mathbf{V}_{k,u} \mathbf{V}_{k,u}^H\).
Using the vectorization identity, we obtain
\begin{align}
    \bm{\Delta}_{k,u} [\mathbf{V}_{k,u}]_{:,s} 
        = ([\mathbf{V}_{k,u}]_{:,s}^T \otimes \mathbf{I}) \vect{\bm{\Delta}_{k,u}} \in \mathbb{C}^{N_r}.
\end{align}
Since the error covariance is isotropic, we have
\begin{align}
    &\mathbb{E} \left[ \bm{\Delta}_{k,u} [\mathbf{V}_{k,u}]_{:,s} [\mathbf{V}_{k,u}]_{:,s}^H \bm{\Delta}_{k,u}^H \mid \hat{\bm{\mathcal{H}}} \right] \nonumber \\
    &= \sigma_{k,u}^2 ([\mathbf{V}_{k,u}]_{:,s}^T \otimes \mathbf{I}) ([\mathbf{V}_{k,u}]_{:,s}^* \otimes \mathbf{I}) \nonumber \\
    &= \sigma_{k,u}^2 ([\mathbf{V}_{k,u}]_{:,s}^T [\mathbf{V}_{k,u}]_{:,s}^*) \otimes \mathbf{I}.
\end{align}
Therefore,
\begin{align}
    &\mathbb{E}[\bm{\Delta}_{k,u} \mathbf{Q}_{k,u} \bm{\Delta}_{k,u}^H \mid \hat{\bm{\mathcal{H}}}] \nonumber \\
    &= \sum_{s = 1}^S \mathbb{E} \left[ \bm{\Delta}_{k,u} [\mathbf{V}_{k,u}]_{:,s} [\mathbf{V}_{k,u}]_{:,s}^H \bm{\Delta}_{k,u}^H \mid \hat{\bm{\mathcal{H}}} \right] \nonumber \\
    &= \sigma_{k,u}^2 \trace{\mathbf{V}_{k,u} \mathbf{V}_{k,u}^H} \mathbf{I}.
\end{align}
Rewrite the received signal as
\begin{align}
    \mathbf y_k
        &= \sum_u \hat{\bm{\mathcal{H}}}_{k,u} \mathbf{V}_{k,u} \mathbf s_{k,u} + \mathbf{z}_k, \\ 
    \mathbf{z}_k
        &= \sum_u \boldsymbol\Delta_{k,u} \mathbf{V}_{k,u} \mathbf{s}_{k,u} + \mathbf n_k.
\end{align}
The independence of the UE symbols and the estimation errors implies that \(\mathbb E[\mathbf z_k\mathbf s_{k,u}^H\mid \hat{\bm{\mathcal{H}}}] = \mathbf{0}\) and \(\mathbb E[\mathbf z_k\mathbf z_k^H\mid \hat{\bm{\mathcal{H}}}] = (\sigma_k^2 + c_{\Delta,k})\mathbf I\), where \(c_{\Delta,k} = \sum_{u} \sigma_{k,u}^2 \trace{\mathbf{Q}_{k,u}}\).
Accordingly, under the channel estimation error, the covariance matrix is given by
\begin{align}
    \overline{\mathbf R}_{k,u} \!\!
        = \!\! \sum_{j \neq u} \mathbf{D}_{k,j} \mathbf{D}_{k,j}^H \!+\! (\sigma_k^2 + c_{\Delta, k}) \mathbf{I} 
        = \!\! \hat{\mathbf R}_{k,u} \!+\! c_{\Delta, k} \mathbf{I}.
\end{align}

Since $\mathbf{D}_{k,u}\mathbf{D}_{k,u}^H$ is positive semidefinite, we have \(\hat{\mathbf R}_{k,u}\succeq\sigma_k^2\mathbf I\), which further yields
\begin{align}
    \hat{\mathbf R}_{k,u}
        \preceq \hat{\mathbf R}_{k,u} + c_{\Delta,k} \mathbf I
        \preceq (1 + \chi_k)\hat{\mathbf R}_{k,u}.    \label{eq:t3en-order}
\end{align}
Then a congruence transformation results in
\begin{align}
    \frac{\mathbf{M}_{k,u}}{1+\chi_k}
        \preceq \mathbf D_{k,u}^H (\hat{\mathbf R}_{k,u}+c_{\Delta,k}\mathbf I)^{-1} \mathbf D_{k,u} 
        \preceq \mathbf{M}_{k,u},
\end{align}
where \(\mathbf{M}_{k,u} = \mathbf D_{k,u}^H\hat{\mathbf R}_{k,u}^{-1}\mathbf D_{k,u}\).
Therefore, by the monotonicity of \(\log_2 \det\), we have
\begin{align}
    \mathrm{SE}_{k,u}^{\mathrm{nom}} \!\!-\! \mathrm{SE}_{k,u}^{\mathrm{LB}} \!\!
        \le \!\! \log_2 \! \det (\!\mathbf{I} \!+\! \mathbf{M}_{k,u}\!) \!-\! \log_2 \! \det (\!\mathbf{I} \!+\!\! \frac{\mathbf{M}_{k,u}}{1 \!+\! \!\chi_k}\!).
\end{align}
Let \(\lambda_1,\cdots,\lambda_{L}\) be the positive eigenvalues of \(\mathbf M_{k,u}\), where \(L = \mathrm{rank}(\mathbf{M}_{k,u}) \leq S\). Then the determinant in the above expression is given by \(\det(\mathbf{I} + \mathbf{M}_{k,u}) = \prod_{\ell=1}^L (1 + \lambda_\ell)\). Thus, the above expression can be rewritten as
\begin{align}
    \mathrm{SE}_{k,u}^{\mathrm{nom}} - \mathrm{SE}_{k,u}^{\mathrm{LB}}
        \le \sum_{\ell=1}^{L} \log_2\frac{1+\lambda_\ell} {1 + \lambda_\ell/(1+\chi_k)}.
\end{align}
Since \(\chi_k > 0\), each ratio satisfies
\begin{equation}
\frac{1+\lambda_\ell}{1+\lambda_\ell/(1+\chi_k)}
=(1+\chi_k)\frac{1+\lambda_\ell}{1+\chi_k+\lambda_\ell}
\le1+\chi_k.
\end{equation}
Summing these bounds proves Eq.~\eqref{eq:t3en-gap}. \hfill$\IEEEQED$

\bibliographystyle{IEEEtran}
\bibliography{ref}
 
\vfill

\end{document}